\documentclass[11pt,a4paper]{article}
\usepackage[T1]{fontenc}
\usepackage{lmodern}
\usepackage{amsmath,amssymb,amsthm}
\usepackage[hmargin=25mm,vmargin=24mm,headheight=14pt,headsep=14pt]{geometry}
\usepackage{microtype}
\usepackage{booktabs,tabularx,enumitem}
\usepackage{fancyhdr}
\usepackage{xcolor}
\definecolor{linkblue}{RGB}{24,64,106}
\usepackage[unicode,colorlinks,allcolors=linkblue,bookmarksnumbered,bookmarksdepth=2]{hyperref}
\hypersetup{
  pdftitle={Discrete-Time Reachability in Parametric Timed Automata Is Undecidable with Two Clocks and Two Parameters},
  pdfauthor={Hu Tan and Xukun Wang},
  pdfkeywords={Parametric timed automata, reachability, discrete time, undecidability, parameter synthesis}
}

\newtheorem{theorem}{Theorem}
\newtheorem{lemma}[theorem]{Lemma}
\newtheorem{corollary}[theorem]{Corollary}
\setlist{leftmargin=*,itemsep=3pt,topsep=5pt,parsep=0pt}
\setlist[itemize]{label=$\bullet$}
\title{Discrete-Time Reachability in Parametric Timed Automata\\
       Is Undecidable with Two Clocks and Two Parameters}
\author{Hu Tan \and Xukun Wang}
\date{}
\newcommand{\email}[1]{\href{mailto:#1}{\texttt{#1}}}
\makeatletter
\renewcommand{\maketitle}{%
  \thispagestyle{plain}%
  \begin{center}
    {\fontsize{15}{18}\selectfont\bfseries\@title\par}
    \vspace{1.3em}
    \begin{minipage}[t]{.51\linewidth}\centering
      {\large Hu Tan\par}\vspace{.4em}
      \footnotesize Academy of Mathematics and Systems Science,\\
      Chinese Academy of Sciences,\\
      Beijing 100190, China\\[.25em]
      \email{tanhu2020@amss.ac.cn}
    \end{minipage}%
    \begin{minipage}[t]{.48\linewidth}\centering
      {\large Xukun Wang\par}\vspace{.4em}
      \footnotesize School of Mathematical Sciences,\\
      Soochow University,\\
      Suzhou 215006, China\\[.25em]
      \email{xukunwang@suda.edu.cn}
    \end{minipage}
  \end{center}}
\makeatother

\begin{document}
\maketitle
\begin{abstract}
We prove that discrete-time reachability in parametric timed automata is undecidable with two
clocks and two parameters, settling a question left open by Alur, Henzinger and Vardi in 1993.
Reducing either count to one restores decidability.

Our construction uses a fixed graph whose initial guard alone depends on the integer input $e$. The
clocks have separate parameters $R'$ and $G$. Each edge tests one clock for equality and resets
only that clock. For every valuation, all runs from the initial configuration terminate and at most
one accepts.

Given $e,R',G$ in binary, we can check acceptance in quasilinear time. Given $e$ and $k>0$ in
binary, deciding whether some accepting valuation satisfies $R'-G=k$ is NP-complete. Given $e$
alone, deciding whether an accepting valuation exists is complete for the recursively enumerable
sets. Undecidability carries over to dense time with integer parameters.

The clocks verify multiplication using orbit tests on interval exchanges with flips. A common
matrix factorization establishes soundness and reduces these tests to permutations of bounded size.

For any two-clock, two-parameter automaton in discrete time and any $k>0$, we compute the
ultimately periodic set of $G$ for which $(G+k,G)$ is accepting. This yields tight bounds on the
number of locations needed to keep the parameters close while retaining undecidability.
\end{abstract}

\section{Introduction}\label{sec:intro}

In a parametric timed automaton, a guard $x=p$ specifies a deadline without fixing its value.
Resetting $x$ restarts the clock but leaves $p$ unchanged. The \emph{reachability problem} asks
whether some fixed parameter valuation allows a run to reach a designated location. If this is an
error location, a negative answer establishes safety for every valuation.

We consider discrete time, with nonnegative integer delays and parameter values. A clock is
\emph{parametric} if a guard compares it with a parameter. In 1993, Alur, Henzinger and
Vardi~\cite[full report, p. 2 and Sect. 3.3]{ahv} proved that reachability is decidable with one
parametric clock and undecidable with three. They left open the case of two.

With three parametric clocks, Bene\v{s} et al.~\cite[Theorem 1]{bbls} showed that even one
parameter suffices for undecidability in a model allowing conjunctive guards. With two parametric
clocks and one parameter, Bundala and Ouaknine~\cite[Definition 4.2 and Theorem 9.8]{bo} proved
decidability for conjunctions of closed comparisons. G\"{o}ller and Hilaire~\cite[Definition 1 and
Theorem 5]{gh} proved EXPSPACE-completeness for guards consisting of a single comparison, possibly
strict. Both decidability results allow arbitrarily many additional clocks tested only against
constants. This left open whether reachability is decidable with two parametric clocks and
arbitrarily many parameters~\cite[Sect. 6.3]{bo},~\cite[p. 905]{gh}.

\paragraph{Main result.} A second parameter suffices for undecidability. We prove that with just
two clocks and two parameters, reachability is complete for the recursively enumerable sets
(r.e.-complete). Reducing either count from two to one restores decidability.

The result holds on a single fixed control graph (Theorem~\ref{thm:main}). The positive integer
input $e$ occurs only in the initial guard $y=2e+1$. Every subsequent guard is one of $x=1$,
$x=R'$, $y=1$ and $y=G$. Each clock has its own parameter, and each edge resets only the clock it
tests. With integer parameters, these equalities force every delay to be an integer. Thus the same
construction proves undecidability in dense time.

For every valuation, all runs from the initial configuration terminate and at most one accepts.
Even counting failed guesses, the size of the execution tree is at most linear in the smaller
parameter value. Although the model allows zero delays, every delay on an accepting run is strictly
positive.

On this same graph, the complexity of reachability depends on whether we are given both parameter
values, only their difference or neither. Each query includes $e$, and $\ell$ denotes the total bit
length of the input.

\begin{center}
\small\renewcommand{\arraystretch}{1.15}
\begin{tabularx}{\linewidth}{@{}l>{\raggedright\arraybackslash}Xl@{}}
\toprule
\textbf{Input} & \textbf{Question} & \textbf{Complexity} \\
\midrule
$e,R',G$ & Is this valuation accepting? & $O(\ell\log\ell)$ time \\
$e,k$ with $k>0$ & Is there an accepting valuation with $R'-G=k$? & NP-complete \\
$e$ & Is there any accepting valuation? & r.e.-complete \\
\bottomrule
\end{tabularx}
\end{center}

For fixed $e$, if one positive difference is feasible, so is every larger one. Yet the threshold is
hard to locate. Let $\kappa(e)$ be the least feasible difference when one exists. There is a fixed
polynomial $K$ such that distinguishing $\kappa(e)\le K(e)$ from $\kappa(e)\ge 2^e$ is NP-hard,
even under the promise that $e$ is sufficiently large and admits an accepting valuation.

\paragraph{What can two deadlines encode?} Alur et al.~\cite[full report, Sect. 3.3]{ahv} reduced
existential Presburger arithmetic with divisibility to two-clock reachability, using a separate
parameter for each arithmetic variable. Bundala and Ouaknine~\cite[Theorems 6.7 and 6.10]{bo}
related reachability with two parametric clocks to emptiness for parametric bounded one-counter
machines. Their simulation of a counter by clocks uses a fresh parameter to bound the counter.

We use the difference $k=R'-G$ to set the range of a working digit. Fixing this range still leaves
$G$ free to encode an arithmetic witness. By the Davis--Putnam--Robinson--Matiyasevich
theorem~\cite[Basic Theorem, p. 3]{matijasevic}, we can take the witness to be a solution of a
fixed system of polynomial equations over the nonnegative integers with input $e$. For a given
solution, we first choose $k$ large enough that each entry fits in one digit. We then choose $G$ so
that the remainders of an integer derived from $G$ encode all the entries at once.

To see how the clocks can use the difference, take $k>0$ and start at $(x,y)=(q,0)$ with
$0\le q\le G$. Test $x=R'$ and then $y=G$, resetting the tested clock each time. The delays must be
$R'-q$ and $q-k$. The pair is executable exactly when $q\ge k$, in which case it leaves $(q-k,0)$.
In the opposite order the second delay is $k-q$, so the pair tests $q\le k$. At $q=k$ both orders
work, but both require a zero delay.

In the construction, unit waits make the step size even, and digits occupy odd positions, avoiding
this tie. Repeated subtraction lets the clocks read individual remainders
(Sections~\ref{sec:reading} and~\ref{sec:verifier}). The moduli are pairwise coprime and grow with
$k$. Hence, once the solution and its auxiliary data fit, the Chinese remainder theorem supplies an
encoding at every larger difference.

\paragraph{Verifying multiplication.} The clocks can now check addition and divisibility.
Congruences alone can miss an error that is a multiple of all the moduli. To verify $g_1g_2$, we
check two products, $Tg_2$ and $(T+g_1)g_2$, whose difference is $g_1g_2$. Both first factors are
at least $T$. We bound $g_1,g_2$ by $T$ and the proposed products by $L$. The ratio $L/T$ must be
unbounded to accommodate arbitrary $g_2$. If we can also enforce $L=O(T^3)$, then for each product
we can choose three pairwise coprime moduli of order $T$ whose product exceeds every possible
error. Each congruence then requires only a divisibility test on affine forms (Section~\ref{sec:divisibility}).

We obtain both growth conditions from orbit tests on \emph{interval exchanges with flips}. Each
exchange permutes integer positions by rearranging six intervals and reversing some of them. The
clocks test whether a marked position ever visits a fixed window. A round of cuts shortens the
exchange while preserving the answer and restoring the interval order and orientations. Reversing
the cuts multiplies the length vector by a fixed matrix $A$. One entry $L$ of $A^r$ grows
exponentially with $r$. Subtracting another entry cancels the dominant term and reveals a
difference $T$ that grows at a slower exponential rate.

For a given exchange, the orbit-counting algorithm of Agol, Hass and Thurston~\cite[arXiv v2, Sect.
4, Theorem 12]{aht} lets us decide in polynomial time whether the mark visits the window
(Section~\ref{sec:valuation}). The reduction poses a different question: what can we infer about
the proposed lengths if all the orbit tests succeed?

The clocks test a candidate matrix $X$ by following the mark in the exchange with lengths $Xu$ for
each vector $u$ in a fixed finite set. They need not determine whether $X$ is a power of $A$.
Together with linear constraints, the tests force $X=A^rV$ for a common exponent $r$ and a
uniformly bounded integer matrix $V$ with $Vu>0$ for every test vector
(Lemma~\ref{lem:factorization}). This suffices to bound $L$ by a constant times $T^3$ for every
passing matrix.

The same factorization gives a quasilinear algorithm for checking a valuation. The bit length of
$T$ determines $r$ up to a bounded error. Trying a constant number of exponents therefore suffices
to reduce all the orbit tests to bounded lengths $Vu$, even when the accepting run is exponentially
long.

\paragraph{Fixing the difference.} Given a two-clock, two-parameter automaton and $k>0$, we can
compute the ultimately periodic set of all $G$ for which $(G+k,G)$ is accepting. Thus synthesis is
effective on each line $R'=G+k$, even though it is undecidable whether any of these lines contains
a solution.

Fixing $k$ bounds neither parameter. In contrast, the dense-time synthesis procedure of Andr\'{e},
Lime and Roux~\cite[Theorems 4.2 and 4.3]{alr} assumes bounded parameter domains, on which it
terminates and is sound and complete for integer valuations.

Theorem~\ref{thm:periodicity} gives tight bounds on the onset of periodicity and on the degree in
$k$ needed to bound the least eventual period. On each line containing a solution, the least such
$G$ lies below the onset plus one period. This limits how close the parameters can be forced to
stay while retaining undecidability.

Fix integers $d,M\ge1$. Requiring $0<R'-G<G^{1/d}$ on every accepting valuation forces the least
$G$ on each feasible line to exceed $k^d$. For reachability to remain undecidable, the number of
locations must therefore grow with $d$. For templates with the input edge of Theorem~\ref{thm:main}
and all other numerical constants at most $M$, the minimum number of locations is
$\Theta(d+d^{3/2}/\sqrt M)$ (Theorem~\ref{thm:locations}).

A large period alone does not rule out a small first solution. In the matching construction, for
each fixed input admitting a solution, the least accepting $G$ grows as a strictly lower power of
$k$ than the least eventual period (Corollary~\ref{cor:minima}).

\section{Model and Main Result}\label{sec:model}

\subsection{Parametric Timed Automata}\label{sec:automata}

We use the discrete-time model of G\"{o}ller and Hilaire~\cite[Definition 1]{gh}, with
$\mathbb N=\{0,1,\ldots\}$. A parametric timed automaton has a finite control graph with initial
and target locations, a nonempty finite set of clocks and a finite set of parameters.

A \emph{configuration} pairs a location with a \emph{clock valuation} assigning each clock a value
in $\mathbb N$. All clocks start at zero. A \emph{parameter valuation} assigns each parameter a
value in $\mathbb N$ for the entire run. We use \emph{valuation} for a parameter valuation and
parameter names for their values, writing $(R',G)$ for a valuation of two parameters.

Each edge carries one guard $z\bowtie b$ and a possibly empty set of clocks to reset. Here $z$ is a
clock, $b$ is a natural number or a parameter, and $\bowtie\in\{<,\le,=,\ge,>\}$. To take the edge,
first advance all clocks by a common delay in $\mathbb N$, possibly zero. The guard must hold at
that instant. Then reset the specified clocks to zero and enter the destination location.

A \emph{path} is a sequence of consecutive edges; locations may repeat. A \emph{run} specifies a
starting configuration and a finite or infinite sequence of transitions, including edges and
delays. Its length is the number of transitions. Unless stated otherwise, runs start in the initial
configuration. A finite run from that configuration to the target is \emph{accepting}. A valuation
is \emph{accepting} if it admits such a run. Reachability asks whether an accepting valuation
exists. For this question we may make the target a sink.

Write $X_b$ for the label testing $x=b$ and resetting only $x$, and $Y_b$ for its analogue on $y$.
The \emph{word} of a path lists its labels in order. Given the valuation and starting clock values,
an executable word over these labels fixes all delays. For instance, at $(x,y)=(s,t)$ the label
$X_b$ is disabled if $s>b$; otherwise it requires delay $b-s$ and leaves $(0,t+b-s)$. A fixed power
denotes a chain of edges and a star allows any finite number of repetitions, including zero.

A \emph{template} fixes the control graph. Only designated numerical constants may vary, each as a
computable function of an input $e$. Every decision problem for a template takes $e$ as part of its
input. A positive integer $k$ is a \emph{feasible difference} for $e$ if some accepting valuation
satisfies $R'-G=k$.

\subsection{Main Result}\label{sec:main}

\begin{theorem}\label{thm:main}
Discrete-time reachability for parametric timed automata with two clocks and two parameters is
complete for the recursively enumerable sets under computable many-one reductions. This holds even
for a single template with positive integer input $e$ and the following properties:
\begin{enumerate}
  \item\label{itm:graph} The only clocks are $x,y$ and the only parameters are $R',G$. The parameters are private: only $x$ is tested against $R'$ and only $y$ against $G$. The initial location cannot be revisited and has a single outgoing edge $Y_{2e+1}$. Every other edge is labeled $X_1,X_{R'},Y_1$ or $Y_G$. Each location has at most two outgoing edges. Every binary choice follows a reset of $y$ and offers $Y_1$ and $Y_G$.
  \item\label{itm:tree} For each valuation, at most one run accepts and all its delays are strictly positive. The entire execution tree has at most $n(1+\min\{R',G\})$ nodes, where $n$ is the number of locations. Each finite run from the initial configuration, including the empty run, counts as one node. Distinct runs count separately even when they end in the same configuration.
  \item\label{itm:complexity} Given $e,R',G$ in binary, one can decide acceptance in deterministic time $O(\ell^2)$ with schoolbook arithmetic and $O(\ell\log\ell)$ with fast arithmetic, where $\ell$ is their total bit length. Given $e$ and $k>0$ in binary, deciding whether $k$ is feasible is NP-complete under polynomial-time many-one reductions. Moreover, there is a fixed polynomial $K$ such that for every sufficiently large $e$ admitting an accepting valuation, the least feasible difference $\kappa(e)$ satisfies either $\kappa(e)\le K(e)$ or $\kappa(e)\ge 2^e$. Distinguishing these cases from $e$ alone is NP-hard even under the promise that $e$ is sufficiently large and admits an accepting valuation.
\end{enumerate}
\end{theorem}

The tree bound excludes infinite runs even for rejecting valuations. The exponential gap in
item~\ref{itm:complexity} is in the value of $e$, not its bit length.

\paragraph{Dense time with integer parameters.} The same template gives r.e.-completeness when
delays range over the nonnegative reals and parameters remain integers. As in the three-clock
construction of Bene\v{s} et al.~\cite[paragraph preceding Theorem 1]{bbls}, equality guards force
integral delays. Indeed, from integral clock values the only possible delay on an enabled edge is
the integer difference between its bound and the tested value. Resets preserve integrality. Since
both clocks start at zero, the two semantics give exactly the same runs for each parameter valuation.

\paragraph{Optimality of the input constant.} Under the discrete semantics of
Section~\ref{sec:automata}, zero delays are allowed, but we require strictly positive delays on
every accepting run for every input and valuation. Fix the graph and retain the private parameters,
equality guards and resets of item~\ref{itm:graph}. Only the initial guard may vary with $e$. Let
$Y_{ae+c}$, for integers $a\ge1$ and $c\ge0$, be the sole exit from a non-target initial location
that cannot be revisited. Reachability is decidable for $a=1$, so the coefficient 2 in $Y_{2e+1}$
is optimal among these affine inputs. For $Y_{2e+1}$, reachability is also decidable if no other
positive numerical constant is allowed (Appendix~\ref{app:constants}).

\subsection{Reduction Overview}\label{sec:overview}

Fix an r.e.-complete set $E\subseteq\mathbb N_{>0}$. By the Davis--Putnam--Robinson--Matiyasevich
theorem~\cite[Basic Theorem, p. 3]{matijasevic}, every recursively enumerable relation has an
existential polynomial representation. To pass from the positive integers of~\cite[p. 1, footnote
3]{matijasevic} to $\mathbb N$, shift each coordinate of the relation up by one, apply the theorem
and substitute $v+1$ for every variable $v$, free or existential. Move negative terms to the other
side and introduce one variable per circuit wire. For $E$ this gives a fixed system of additions
and multiplications over $\mathbb N$ with a solution exactly when $e\in E$.

The parameters encode the wire values and auxiliary integers as a tuple of \emph{fields}
$\mathbf u=(u_0,\ldots,u_{t-1})\in\mathbb N^t$, with $u_0=e$ and $u_1=1$. The clocks can read these
fields but cannot change them. They check linear constraints, divisibility of a nonnegative integer
by a positive one, and the following \emph{orbit test}. The quantities compared, dividends,
divisors and interval lengths can all be integer affine forms in the fields.

Arrange six labeled intervals of positive integer lengths in two rows, each partitioning the
integer positions in $[0,S)$, where $S$ is the total length. A permutation maps each top interval
to its bottom copy, preserving order for a positive label and reversing it for a negative one. Mark
the first position of the fourth top interval. Does its orbit meet the window $[0,D)$, counting an
initial hit? The orders, signs and window size $D\in\mathbb N_{>0}$ are fixed. Only the lengths
vary, subject to $S\ge D$.

Two clocks suffice to implement any fixed list of these checks (Sections~\ref{sec:reading}
and~\ref{sec:verifier}). To certify multiplication by divisibility, we need a bound on the error in
a proposed product. A single family of orbit tests supplies this bound for all gates. The
underlying matrix factorization (Lemma~\ref{lem:factorization}) also lets us check a valuation
without simulating the run (Section~\ref{sec:valuation}).

\section{Reading Encoded Integers with Two Clocks}\label{sec:reading}

The parameters hold the entire tuple. The clocks need only one working digit. In radix $B\ge2$ we
represent $0\le c<B$ by $(x,y)=(2c+1,0)$. The odd values lie strictly between 0 and $2B$, leaving
room for positive delays at both ends of a read. We must enforce this spacing using only equality guards.

\subsection{Subtraction and Residue Reading}\label{sec:subtraction}

The input edge $Y_{2e+1}$ leaves $(x,y)=(2e+1,0)$. Choose a phase $a\in\{2,3\}$ once for the run and put
\[
  k=R'-G,\qquad W=2B=k-a,\qquad 2Q=G+a.
\]
For this phase, $k$ determines a candidate width $W$, and the remainders of $Q$ will encode the
fields. For now $k$ may be nonpositive and $B,Q$ may be half-integral.

\paragraph{Subtraction and comparison.} From $(q,0)$ the last two delays of $Y_1^a X_{R'}Y_G$ are
$G+W-q$ and $q-W$. Thus the word leaves $(q-W,0)$ whenever it is executable. Prepending $Y_G$ adds
$G$ to $q$, reducing the delay at $X_{R'}$ to $W-q$. The prefix through this edge tests exactly
$q\le W$; the final $Y_G$ would also require $q+G-W\ge0$.

To subtract $rW+h$ for fixed integers $r\ge1$ and $h\ge0$, use
\[
  \mathsf{Sub}(rW+h)=(Y_1^a X_{R'}Y_G)^{r-1}Y_1^a X_{R'}X_1^h Y_G.
\]
For $W\ge0$ and $0\le q\le G$ this word is executable exactly when $q\ge rW+h$ and then leaves
$(q-rW-h,0)$. Indeed, each subtraction of $W$ leaves at most $G$, so each $X_{R'}$ has delay at
least $W$. The $h$ unit steps reduce the final delay by $h$.

\paragraph{Field moduli.} A read adds $G$ and then subtracts whole blocks. To obtain either sign of
$u_i$ this way, we encode $-u_i$ and $u_i$ under different moduli. Number the copies $(i,-),(i,+)$
by $2i,2i+1$, respectively. Put $s=2t$, $a_j=12s!(j+1)$ and $m_j=a_j(B+2)+1$ for $0\le j<s$. These
moduli are integral even for half-integral $B$.

We use G\"{o}del's remainder encoding~\cite[proof of Hilfssatz 1, pp. 192--193]{godel} in the
following form. For positive integers $s,K$ with $s!\mid K$ and any $z\in\mathbb N$, the numbers
\begin{equation}\label{eq:coprime}
  1+K(j+1)z\qquad(0\le j<s)
\end{equation}
are pairwise coprime: each nonzero index difference divides $K$, as required in G\"{o}del's
argument. For integral $B>0$ take $K=12s!$, $z=B+2$ to obtain the field moduli.

\paragraph{Reading a residue.} To read modulo $m$, subtract blocks of size $2m$, adjusting the
first for the phase and a shift $f$. For $m=u(B+2)+v$ and $f=\alpha B+\beta$ with fixed integer
coefficients, define
\[
  \mathsf{Read}(m,f)=Y_G\,\mathsf{Sub}(2(m+f)-a)\,\mathsf{Sub}(2m)^*.
\]
The first \emph{block} subtracts $2(m+f)-a=(u+\alpha)W+4u+2v+2\beta-a$. Each further block
subtracts $2m=uW+4u+2v$. We use only choices for which both amounts have the form $rW+h$ with
$r\ge1$ and $h\ge0$.

\begin{lemma}\label{lem:read}
Let $p,N\in\mathbb N$ with $N\ge1$. A read $\mathsf{Read}(m,f)$ with $N$ blocks in total is
executable from $(p,0)$ if and only if
\begin{equation}\label{eq:read}
  p\le W,\qquad p'=p+2(Q-Nm-f)\ge0.
\end{equation}
It ends at $(p',0)$. The delays at the first $X_{R'}$ and last $Y_G$ are $W-p$ and $p'$, respectively.
\end{lemma}

\begin{proof}
The leading $Y_G$ advances $x$ to $p+G$. The first $X_{R'}$ requires $p\le W$. After one
subtraction of $W$ the value is at most $G$. All remaining subtractions are nonnegative, so they
succeed exactly when the final value $p+G-2Nm-2f+a=p'$ is nonnegative. Each later $X_{R'}$ has
delay at least $W$ and each $Y_G$ inside a block has delay at least $p'$.
\end{proof}

\paragraph{Validation.} A read may exit too early, with $p'>W$. Call a completed read
\emph{validated} if $p'\le W$. The next read checks this at its first $X_{R'}$. After the last
read, $Y_GY_1^a X_{R'}$ performs the same check before the target or a rejecting sink. A sequence
of reads \emph{succeeds} if it executes and its last output passes validation.

\subsection{Calibration}\label{sec:calibration}

\paragraph{One block count per modulus.} The first read after the input requires $W\ge2e+1\ge3$. In
any sequence of validated reads starting there,~\eqref{eq:read} gives
$Q-Nm=f+(p'-p)/2\in[f-B,f+B]$. If this interval lies in $[0,m)$, then $N=\lfloor Q/m\rfloor$
regardless of the starting value and shift. Write $Q\bmod m=Q-m\lfloor Q/m\rfloor$, also for
half-integral $Q$.

For $0\le u_i<B$ prescribe the remainders $2B-u_i$ and $3B+u_i$. The offsets $2B,3B$ leave room to
shift the digit in either direction. Put $b_{(i,-)}=2$, $b_{(i,+)}=3$ and write
\[
  \mathsf{Read}_j(z)=\mathsf{Read}(m_j,b_jB+z),\qquad \rho_j=(Q\bmod m_j)-b_jB.
\]
All field reads use $z\in\{0,\pm B,\pm(B-2)\}$. Since $W\ge3$, we have $|z|\le B$ and
$B\le f=b_jB+z\le4B$. Thus $[f-B,f+B]\subseteq[0,5B]\subset[0,m_j)$. Both block types have the
required form since $a_j\ge12\cdot4!$.

Consequently a validated $\mathsf{Read}_j(z)$ from $0\le p\le W$ exists exactly when
$N_j=\lfloor Q/m_j\rfloor\ge1$ and $p'=p+2(\rho_j-z)\in[0,W]$. It uses exactly $N_j$ blocks.

\paragraph{Calibrating the unit.} To force $\rho_{(1,\pm)}=\pm1$, make two round trips of distance
$W-2$ each way. This leaves only two units of slack. Using the same modulus in both directions
makes any error accumulate. For $\sigma\in\{-,+\}$, interpreted as $-1,+1$ in expressions, take
$j=(1,\sigma)$ and put
\[
  \mathsf{Cal}_\sigma=\big(\mathsf{Read}_j(\sigma-(B-1))\,\mathsf{Read}_j(\sigma+(B-1))\big)^2.
\]
The intended moves alternate between $W-2$ and $-(W-2)$. Each has the same error
$d=2(\rho_j-\sigma)\in\mathbb Z$ since $2Q,2B,m_j$ are integral. Let $p_0$ be the starting value
and $p_i$ the output after $i$ reads. On success all five values lie in $[0,W]$, and
\[
  p_3-p_0=3d+(W-2),\qquad p_4-p_1=3d-(W-2).
\]
Both displacements have absolute value at most $W$, so $3|d|+W-2\le W$ and $d=0$. Conversely, if
$\rho_j=\sigma$ and $N_j\ge1$, the outputs alternate between $p_0+W-2$ and $p_0$. Calibration then
succeeds exactly for $0\le p_0\le2$ and restores $p_0$.

After the input edge use the prefix
\begin{equation}\label{eq:prefix}
  \mathsf{Read}_{(0,-)}(0)\ \mathsf{Cal}_-\ \mathsf{Cal}_+.
\end{equation}
\begin{lemma}\label{lem:calibration}
If~\eqref{eq:prefix} succeeds, then $B,Q$ are positive integers, $B>e\ge1$ and the prefix leaves
the clocks at $(1,0)$. Moreover, $\rho_{(0,-)}=-e$ and $\rho_{(1,\pm)}=\pm1$.
\end{lemma}

\begin{proof}
The unit remainders are $2B-1$ and $3B+1$. Their difference $B+2$ is integral because both are
remainders of the same $Q$ modulo integers. Hence $B$ and then $Q$ are integers, and $2B\ge2e+1$
gives $B>e$. By~\eqref{eq:read} the first output is odd, and by calibration it is at most 2. It
must be 1, forcing $\rho_{(0,-)}=-e$.
\end{proof}

\subsection{Validated Reads}\label{sec:validation}

If~\eqref{eq:prefix} succeeds, $W$ is even and $Q$ is integral by Lemma~\ref{lem:calibration}.
Hence~\eqref{eq:read} preserves parity in every field read, including those in~\eqref{eq:prefix}.
The odd integers in $[0,W]$ are exactly the digit encodings $2c+1$, so $0<x<W$ at both ends of each
validated read. Since $Q\ge3B+1$ also gives $G>0$, the delay bounds in Lemma~\ref{lem:read} and its
proof imply strictly positive delays throughout the reads and the final check.

Fix $e,k,a$. For $\mathbf u\in\mathbb N^t$ with $u_0=e,u_1=1$, put $\delta_{(i,\pm)}=\pm u_i$. We
say that $G$ \emph{encodes} $\mathbf u$ if $B,Q$ are positive integers, every field is a digit and
\begin{equation}\label{eq:residues}
  Q\equiv b_jB+\delta_j\pmod{m_j}\qquad\text{for every }j.
\end{equation}
The right sides lie in $(B,4B)$, so~\eqref{eq:residues} is equivalent to $\rho_j=\delta_j$ for all
$j$. The two unit remainders differ, so $Q\ge\min\{m_{(1,-)},m_{(1,+)}\}>4B$; otherwise both would
equal $Q$. Thus $Q$ exceeds every prescribed remainder and every block count $N_j$ is positive. The
first read in~\eqref{eq:prefix} leaves $x=1$ and both calibrations succeed. For $w\in\{-1,0,1\}$,
Section~\ref{sec:calibration} gives a validated $\mathsf{Read}_j(wB)$ from digit $c$ exactly when
\begin{equation}\label{eq:update}
  c'=c+\delta_j-wB\quad\text{is a digit}.
\end{equation}
To test for zero, combine the outward move of $\mathsf{Cal}_-$ with the return move of
$\mathsf{Cal}_+$. By Lemma~\ref{lem:calibration} the word
$\mathsf{Zero}=\mathsf{Read}_{(1,-)}(-B)\,\mathsf{Read}_{(1,+)}(B)$ adds and then subtracts $B-1$
in digit coordinates. It succeeds exactly at zero and restores it. Complete initialization
after~\eqref{eq:prefix} by executing $\mathsf{Read}_{(i,+)}(0)\,\mathsf{Read}_{(i,-)}(0)\,\mathsf{Zero}$
for each $i\ne1$ in increasing order.

\begin{lemma}\label{lem:initialization}
For a fixed input, valuation and phase, initialization succeeds if and only if $G$ encodes a tuple.
In that case the tuple is unique. All runs that validate the last initialization read agree through
the final $Y_G$ of that read. Every subsequent validated field read $\mathsf{Read}_j(wB)$ obeys~\eqref{eq:update}.
\end{lemma}

\begin{proof}
Lemma~\ref{lem:calibration} fixes $\rho_{(0,-)}=-e$ and both unit remainders. For $i\ne1$ the
positive read from zero reaches the digit $u_i=\rho_{(i,+)}$. The negative read must return to
zero, forcing $\rho_{(i,-)}=-u_i$. In particular $u_0=e$. Conversely,~\eqref{eq:residues} ensures
success of~\eqref{eq:prefix}, and~\eqref{eq:update} realizes every pair of reads and its zero test.
All block counts are fixed by Section~\ref{sec:calibration}.
\end{proof}

\section{A Two-Clock Verifier}\label{sec:verifier}

\subsection{Arithmetic Checks}\label{sec:arithmetic}

To add $u_i$, use its positive copy with $w\in\{0,1\}$ in~\eqref{eq:update}. To subtract $u_i$, use
its negative copy with $w\in\{-1,0\}$. In either case, exactly one choice of $w$ gives a digit and
indicates a carry ($w=1$), a borrow ($w=-1$) or neither. In radix 7, subtracting 5 from 2 gives 4
with a borrow. Adding 5 back gives 2 with a carry. Thus the control learns $2<5$ without losing the digit.

\paragraph{Affine updates.} Represent the working integer as $z=rB+c$, with the digit $c$ in the
clocks and the signed quotient $r$ in the finite control. When a read adds $\delta_j$, update $r$
to $r+w$: by~\eqref{eq:update}, $(r+w)B+c'=z+\delta_j$. A fixed sequence of reads thus adds any
integer affine form in the fields, using $u_1=1$ for constants.

To test $z<F$ for such a form $F$, subtract $F$, record whether the new quotient is negative and
add $F$ back. This works because $rB+c<0$ exactly when $r<0$. Comparisons with $F$ and $F+1$ decide
equality. Each update or comparison uses a fixed number of reads, each changing the quotient by at
most one. Thus a uniform bound on $|z|/B$ at loop boundaries bounds the quotient even during
updates. Reject if the quotient leaves this range.

Check linear constraints by comparing zero with affine forms. Before starting the loops, check that
divisors and lengths are positive, dividends are nonnegative and each exchange has $S\ge D$. To
test divisibility, load the dividend and subtract the divisor as long as the result would be
nonnegative. The value decreases from the dividend, which is $O(B)$ because it is a fixed affine
form. To check that the remainder is zero, require $r=0$ and apply $\mathsf{Zero}$ to the digit.
Each successful check leaves $z=0$.

\subsection{Orbit Tests}\label{sec:orbits}

A flip preserves the offset within an interval if we measure it from the opposite end. Use one bit
to store the orientation. Represent a position $z$ by $z$ in forward orientation and by $S-1-z$ in
reverse. Start in forward orientation at the mark $z_0$, the sum of the first three lengths. The
window test asks whether the stored value is below $D$ in forward orientation or at least $S-D$ in reverse.

The oriented starts of $[a,a+\ell)$ are $a$ and $S-a-\ell$, both affine forms. Locate the current
top interval by comparisons and subtract its oriented start. Toggle the bit for a flip, then add
the start of the bottom copy in the resulting orientation. Between moves the stored value lies in
$[0,S)$. Since $S=O(B)$, Section~\ref{sec:arithmetic} applies even when $S>B$.

Test the window before the first move. After each move reject on returning to the mark, comparing
with $z_0$ or $S-1-z_0$ according to the orientation. Otherwise test the window again. A return
closes the orbit even if the bit has changed, since the permutation acts on positions. On a hit,
subtract 1 until the stored value is zero.

\subsection{Implementing the Control Graph}\label{sec:graph}

Guessing a carry or borrow before a read could create two long branches. Instead, the two choices
share the blocks, and the exit reports the carry or borrow.

\paragraph{Exit positions.} For a single shift, offer an exit after each block. For two shifts
$f,f+B$, start with $f$ and split each repeated block as
\[
  \mathsf{Sub}(2m)=\mathsf{Sub}(W)\,\mathsf{Sub}(2m-W).
\]
Use this split only after initialization and only for field moduli, so $m>2B$ and both subtractions
have the required form. Offer an early exit just before $\mathsf{Sub}(W)$ and a late exit just
after it. Skipping both continues the repetition. The extra subtraction reduces the output by
$W=2B$, exactly as changing $f$ to $f+B$ in~\eqref{eq:read}. Conversely, if~\eqref{eq:read} holds
for $f+B$ with output $p'$, the same $N$ blocks with shift $f$ leave $x=p'+W\in[W,G]$. This enables
the extra subtraction, whose last two delays $G-p'$ and $p'$ are positive on a validated digit
update since $0<p'<W<G$.

For addition use $f=3B$, giving $w=0,1$ at the two exits: a late exit reports a carry. For
subtraction use $f=B$, giving $w=-1,0$: an early exit reports a borrow.
\[
  \begin{array}{ccccc}
\text{early} & \xrightarrow{\mathsf{Sub}(W)} & \text{late} & \xrightarrow{\mathsf{Sub}(2m-W)} &
\text{next early} \\
\big\downarrow\, Y_GY_1^aX_{R'} && \big\downarrow\, Y_GY_1^aX_{R'} && \\
\text{validate shift } f && \text{validate shift } f+B &&
\end{array}
\]
Each downward chain validates the output at the chosen exit. The chain begins the next read or
leads to a sink. Even a branch rejecting an overflow must complete this check to reach its sink.

\paragraph{Decisions.} At an exit the clocks are $(q,0)$ just after $Y_G$, with $0\le q\le G$.
Leaving starts with $Y_G$; continuing starts with $Y_1$.

\paragraph{Phase choice.} In the first read replace $Y_GY_1^a X_{R'}$ by $Y_1^iY_GY_1^2X_{R'}$ with
$i\in\{0,1\}$ and $a=2+i$. This preserves duration and final clock values. Every binary choice now
follows a reset of $y$ and offers $Y_G$ and $Y_1$. Keep the phases separate up to the target.

Each decision location records the instruction, exit position and finite control data. Give each
chain to the next decision or sink its own internal locations and each rejecting chain its own
sink. Make the target a sink.

\subsection{Correctness and Termination}\label{sec:termination}

A \emph{witness} is a tuple with $u_0=e,u_1=1$ satisfying all checks. It is \emph{bounded} for
radix $B$ if $\max_i u_i<B$. Only the fields need to fit in one digit.

\begin{lemma}\label{lem:witness}
Fix $k\in\mathbb Z$. Take $a\in\{2,3\}$ congruent to $k$ modulo 2 and put $B=(k-a)/2$. For
$G,G+k\in\mathbb N$, the valuation $(G+k,G)$ is accepting if and only if $G$ encodes a bounded
witness. The accepting run is then unique. For $B>0$ each bounded witness corresponds to one full
residue class of $G$ modulo $P_k=2\prod_jm_j$.
\end{lemma}

\begin{proof}
Lemma~\ref{lem:calibration} forces the phase since $k-a=2B$ must be even.
Lemma~\ref{lem:initialization} fixes the tuple and all block counts. At each validated
update~\eqref{eq:update} determines the exit and new quotient. Thus the checks succeed exactly for
a bounded witness and the successful path is unique. Its labels fix the delays, which are positive
by Sections~\ref{sec:validation} and~\ref{sec:graph}.

For $B>0$ the moduli are pairwise coprime by~\eqref{eq:coprime}. The Chinese remainder theorem
gives one class of $Q$ modulo $P_k/2$ satisfying~\eqref{eq:residues}, hence one class of $G$ modulo
$P_k$. Every nonnegative member, even the least, gives a positive integral $Q=(G+a)/2$, so $Q>4B$
by~\eqref{eq:residues}. Distinct tuples differ in some positive-copy residue.
\end{proof}

\begin{lemma}\label{lem:tree}
For every input and parameter valuation, the decision nodes of the execution tree in each phase are
totally ordered by ancestry. Every run from the initial configuration terminates, and the tree has
at most $n(1+\min\{R',G\})$ nodes.
\end{lemma}

\begin{proof}
At an exit, leaving can reach the next decision or a sink only if $q\le W$: the first $X_{R'}$
checks this even on an overflow rejection. Continuing can reach the next decision only if $q$
covers the subtraction up to that decision. With a single exit this requires $q\ge2m>W$, even
before calibration, since the first block forces $W\ge2e+1$ and the field moduli exceed $B$.

With two exits, continuing requires $q\ge W$ at an early exit and $q\ge2m-W>W$ at a late one. The
only overlap is $q=W$ at an early exit. Two exits are used only after initialization, when $W$ is
even and~\eqref{eq:read} makes the output of each completed field block odd, even if it exceeds
$W$. Thus both branches may start, but at most one reaches another decision or a sink. If two
decisions in a phase were incomparable, both branches at their last common ancestor would reach a
decision. Thus all decisions within one phase lie on a single path.

No read can repeat blocks forever: each full repetition subtracts $2m>0$ from a nonnegative value.
Nor can a run complete infinitely many reads. Each new read validates the preceding output.
Initialization takes a fixed number of reads, subtraction loops strictly decrease a nonnegative
integer and the first-return rule stops each orbit test within $S$ moves.

A decision location on this single path cannot recur with the same $q$: the intervening path could
then repeat forever. Thus it occurs at most $G+1$ times. Each internal location or rejecting sink
belongs to one chain, attempted at most once per visit to its source since equality guards
determine all delays. This count includes histories that stop just before a disabled final edge.
The target occurs at most once by Lemma~\ref{lem:witness}.

Each location in the phase selection occurs at most once. If either phase executes its first
$X_{R'}$, then $W\ge2e+1$ gives $R'>G$. Otherwise all runs stop in the acyclic prefix. Summing over
locations gives at most $n(1+\min\{R',G\})$ nodes without merging histories.
\end{proof}

\section{Multiplication from Orbit Tests}\label{sec:multiplication}

\subsection{From Divisibility to Multiplication}\label{sec:divisibility}

A congruence $g_1g_2\equiv z$ modulo a function of $g_1$ alone cannot detect adding that modulus to
$z$. We need a combined modulus larger than any possible error. Introduce a positive shift $T$
common to all gates and a field $z'$ for each gate $g_1g_2=z$. Check $Tg_2=z'$ and
$(T+g_1)g_2=z'+z$. Both first factors are at least $T$, and subtracting the equalities recovers the
original equation.

An upper bound $L$ on the shifted products must accommodate arbitrarily large second factors, yet
allow a fixed number of congruences to rule out errors. We construct tests on positive integers
$T,L$ and auxiliary fields such that
\begin{equation}\label{eq:rates}
  L/T\text{ is unbounded},\qquad L\le C_0 T^3
\end{equation}
over the set of passing tuples, for an effectively computable positive integer $C_0$. All gates
share the same $T,L$. At each gate require $g_1,g_2\le T$ and $z'+z\le L$. For both $(U,w)=(T,z')$
and $(U,w)=(T+g_1,z'+z)$, check
\[
  1+hU\mid hw+g_2\qquad(h=6C_0,12C_0,18C_0).
\]
These tests use only affine forms. Since $hw+g_2=h(w-Ug_2)+(1+hU)g_2$ and $h$ is invertible modulo
$1+hU$, each modulus divides $w-Ug_2$. The three moduli are pairwise coprime by~\eqref{eq:coprime}
with $s=3$ and $K=6C_0$. Their product exceeds $C_0U^3\ge\max(w,Ug_2)$, forcing $w=Ug_2$.

Conversely, given a circuit solution, choose a passing tuple with $T$ and $L/T$ both larger than
twice every operand. This is possible since $L/T$ is unbounded but at most $C_0T^2$. Then $z'=Tg_2$
works at every gate: $(T+g_1)g_2\le2Tg_2\le L$.

Reversing a sequence of cuts on an interval exchange produces pairs with unbounded $L/T$. The
difficulty is to enforce the cubic bound on \emph{every} passing tuple. The clocks test orbits only
on the original lengths. We use cuts to deduce the bound from the outcomes of these tests.

\subsection{Cutting an Interval Exchange}\label{sec:cutting}

We use Rauzy induction for interval exchanges with flips~\cite[Sect. 2]{nogueira}. A \emph{cut}
replaces the exchange by its first-return map on a shorter prefix. We follow Nogueira, Pires and
Troubetzkoy~\cite[arXiv v1, Sects. 2 and 4.1]{npt}, who record the signed bottom position of each
top label. We list the signed labels in bottom order.

Suppose the last intervals in the two rows have different labels and unequal lengths. The longer
interval wins. Write 0 for a top win and 1 for a bottom win, corresponding respectively to the maps
$a,b$ and reconstruction matrices $M_a,M_b$ of~\cite[arXiv v1, Sect. 4.1]{npt}. Delete a suffix
equal in length to the loser and shorten the winner by that amount. In the row ending in the loser,
move the loser's label just after a positive winner or just before a negative winner. Multiply the
loser's sign by the winner's sign and renumber in top order.

For integer lengths, identify each position $z$ with the midpoint $z+1/2$. The exchange permutes
these midpoints and no cut passes through one. The deleted suffix lies in the last top interval,
whose image precedes the last bottom interval since their labels differ. Thus the suffix maps into
the retained prefix. Every cycle meets this prefix and restricts to a single cycle of the induced permutation.

\paragraph{Following the mark.} Let $j$ index the top interval whose first position is marked,
initially $j=4$. A top win leaves $j$ unchanged. When the bottom interval with unsigned label $b$
wins, its top copy splits in two:
\begin{itemize}
  \item If $j<6$, keep the position and increase $j$ by one exactly when $j>b$. For $j=b$ the mark begins the left piece regardless of sign.
  \item If $j=6$, the cut deletes the mark. In this case the winner is positive in every sequence we use. The preimage of the first deleted position then starts the right piece. Mark this preimage instead: it lies on the same cycle and has index $b+1$.
\end{itemize}
On a prefix of length $S'$ use the window $[0,\min(D,S'))$. If $S'\ge D$, restricting the marked
cycle preserves all visits to the window. If $S'<D$, every old cycle meets the prefix, which lies
entirely in the window. Thus cuts preserve the answer, and reducing the total length to at most $D$
certifies success.

To certify failure, look for a cut after which the first $h<j$ labels form the same set in both
rows, ignoring signs. The corresponding prefix and its complement are invariant. If the prefix has
length at least $D$, it contains the window but excludes the mark.

\subsection{Two Growth Rates}\label{sec:growth}

Number the top intervals $1,\ldots,6$ and take bottom row $(-6,-4,1,-2,-3,-5)$. The 18 cuts
\texttt{000100101010011101} restore this signed row and the marked index $j=4$. Call this sequence
a \emph{round}. Undoing a cut restores the old labels and adds the loser's length back to the
winner. Over one round this gives the reconstruction matrix
\[
  A=\begin{pmatrix}
    2&1&1&2&1&1 \\
    0&2&2&1&1&0 \\
    0&1&2&0&0&0 \\
    1&1&1&2&1&0 \\
    2&2&2&3&2&1 \\
    3&5&6&5&3&2
  \end{pmatrix}.
\]
A round takes $Au$ back to $u$ for every positive real length vector $u$: in reverse order each
addition makes the winner strictly longer than the loser. For integer lengths the round also
preserves the orbit test. Vectors are columns and inequalities are entrywise. The characteristic
polynomial of $A$ is
\[
  (z-1)(z^2-3z+1)(z^3-8z^2+6z-1).
\]
Its roots in decreasing order are $\lambda,\mu,1,\sigma,\nu,\tau$, with $\mu,\nu$ the quadratic
roots and $1<\mu<\lambda<\mu^3$. For each root $t$ let $v_t$ be the right eigenvector with first
entry 1. In particular $v_1=(1,-1,1,-1,0,1)^\top$, and $v=v_\lambda>0$ by the formula in Section~\ref{sec:lemma-proof}.

\paragraph{Reading the rates.} Every positive length vector lies between two positive multiples of
$v$. Applying $A^r$ preserves these bounds up to the factor $\lambda^r$, so all six lengths grow as
$\Theta(\lambda^r)$. To reveal the slower rate $\mu$, subtract two entries in the first row of $A^r$.

More generally, let $X$ be a nonnegative integer matrix satisfying $AX=XA$ and $Xv_1=v_1$. Since
$A$ has simple spectrum, $X$ preserves each eigenline: $Xv_t=c_t(X)v_t$ with $c_t(X)=(Xv_t)_1$. Take
\[
  L=X_{1,4},\qquad T=T(X)=X_{1,4}-X_{1,2},\qquad T>0.
\]
For $t=\mu,\nu$ we have $v_t=(1,2-t,-1,t-2,1,0)^\top$. The difference $v_\mu-v_\nu$ vanishes
outside coordinates 2 and 4. Taking the first coordinate of $X(v_\mu-v_\nu)$ gives $(\mu-\nu)T=c_\mu(X)-c_\nu(X)$.

For $X=A^r$ with $r\ge1$ this yields $T=(\mu^r-\nu^r)/(\mu-\nu)$. The fourth column of $A^3$ is
positive, so comparison with $v$ gives $L=\Theta(\lambda^r)$. In particular $L/T$ is unbounded.

\paragraph{Why affine tests do not suffice.} The matrices $X=A+jP$, where $j\in\mathbb N$ and
$P=(A-I)(A^2-3A+I)$, obey the same affine constraints but violate any uniform cubic bound. Indeed
$P$ annihilates $v_1,v_\mu,v_\nu$, and direct multiplication gives $P>0$ and $P_{1,4}=P_{1,2}=65$.
Thus $T=1$ while $L=2+65j$. To exclude such matrices we test orbits for lengths derived from $X$.

\paragraph{Encoding the matrix.} Let $\mathbf x=(x_1,\ldots,x_6)$ be the first row of $X$ and $K_A$
the matrix with rows $e_1^\top A^i$ for $0\le i<6$, where $e_1$ is the first coordinate vector.
Direct calculation gives $\det K_A=-1$. Since $AX=XA$, the rows of $K_A X$ are $\mathbf x A^i$, so
the first row determines $X$ by integer linear forms. Conversely, any integer row $\mathbf x$ gives
a commuting matrix: take $X=\sum_{i=0}^5\eta_i A^i$ with $(\eta_0,\ldots,\eta_5)=\mathbf x K_A^{-1}$.

Since $X$ preserves the eigenline of $v_1$ and $(v_1)_1=1$, the condition $Xv_1=v_1$ reduces to
$\mathbf x v_1=1$, or $x_1=1+x_2-x_3+x_4-x_6$. Encode only $x_2,\ldots,x_6$ as fields and check
$X\ge0$ and $T>0$ by affine comparisons. The remaining entries need not fit in one digit.

\subsection{From Orbit Tests to a Bounded Residual Matrix}\label{sec:residual}

A \emph{probe} is a fixed vector $u\in\mathbb N_{>0}^6$ of coordinate sum $D$. For each probe, use
the entries of $Xu$ as lengths. Check that these affine forms in the five fields are positive and
sum to at least $D$, then test whether the mark visits $[0,D)$. Every power $X=A^r$ with $r\ge1$
passes every probe: after $r$ rounds the lengths are $u$, so the window covers all remaining positions.

This gives the unbounded ratio in~\eqref{eq:rates}. For the cubic bound we need a partial converse:
every passing matrix must be a power of $A$ times a bounded integer matrix.

\begin{lemma}\label{lem:factorization}
For $D=10^{10}$ and $M_V=5D$, one can construct 58 probes of coordinate sum $D$ with the following
property. Let $X$ be a nonnegative integer $6\times6$ matrix satisfying $AX=XA$, $Xv_1=v_1$ and
$X_{1,4}>X_{1,2}$. Suppose that for every probe $u$, the lengths $Xu$ are positive, have sum at
least $D$ and pass the orbit test. Then there exist $r\in\mathbb N$ and $V\in\mathbb Z^{6\times6}$
such that
\[
  X=A^rV,\qquad |V_{i,j}|\le M_V,\qquad Vu>0\quad\text{for every probe }u.
\]
\end{lemma}

The exponent $r$ is chosen from $X$ alone, before selecting a probe that could witness failure.
Thus the same number of rounds reduces all probes to bounded lengths. Even if $V$ has negative
entries, $Vu>0$ makes the $r$ rounds from $Xu$ to $Vu$ legal. The growth of $T$ lets us estimate
$r$ directly from the binary input (Section~\ref{sec:valuation}).

\paragraph{The cubic bound.} Put $\Gamma=7M_V$ and $J_*=\Gamma(\Gamma+3)$. Since $V=A^{-r}X$
commutes with $A$, the identity for $T$ gives
\[
  (\mu-\nu)T=\mu^r c_\mu(V)-\nu^r c_\nu(V).
\]
The two quadratic eigenvectors have $\ell_1$ norms $2+\sqrt5$ and $4+\sqrt5$, so
$|c_t(V)|\le\Gamma$ for $t=\mu,\nu$. Both values have the form $c_t(V)=a+bt$ with the same integers
$a,b$. If either value vanished, irrationality would force $a=b=0$, contrary to $T>0$. Thus their
product $a^2+3ab+b^2$ is a nonzero integer and $|c_\mu(V)|\ge1/\Gamma$. Using $\mu-\nu=\sqrt5$,
$\nu<1$ and $T\ge1$ gives
\[
  T\le 2\Gamma\mu^r/\sqrt5<\Gamma\mu^r,\qquad \mu^r\le\Gamma(\sqrt5 T+\Gamma)\le J_*T.
\]
Since $\min_i v_i>1/14$ (Section~\ref{sec:lemma-proof}), the fourth column of $V$ is bounded in
absolute value by $14M_Vv$. Applying $A^r$ gives $L\le14M_V\lambda^r$. Hence $\lambda<\mu^3$
gives~\eqref{eq:rates} with $C_0=14M_VJ_*^3$.

\subsection{Proof of Lemma~\ref{lem:factorization}}\label{sec:lemma-proof}

Remove powers of $A$ from $X$ as long as the eigenvalue on $v$ remains maximal in absolute value.
If this eigenvalue is still large at the last such step, an invariant prefix will separate the mark
of one probe from its window.

Since $X$ is nonzero and nonnegative and $v>0$, we have $c_\lambda(X)>0$. For $r\in\mathbb N$ put
$c=\lambda^{-r}c_\lambda(X)$ and normalize:
\[
  A^{-r}X=cF,\qquad Fv=v,\qquad Fv_t=\omega_t v_t\quad(t\ne\lambda).
\]
Here $\omega_t=t^{-r}c_t(X)/c$. At $r=0$, $F$ is nonnegative and fixes $v$, so
$\operatorname{diag}(v)^{-1}F\operatorname{diag}(v)$ is row-stochastic. Thus all five ratios lie in
$[-1,1]$. Each inverse step multiplies $\omega_t$ by $\lambda/t$. Since $c\omega_1=1$ and $c$ tends
to zero, there is a last $r$ with all ratios in the cube $[-1,1]^5$.

Fix this $r$ and put $V=A^{-r}X=cF$. Since $\det A=1$, $V$ is integral. The eigenbasis is fixed, so
each entry of $F$ is affine in the ratios and bounded on the cube. If $c\ge\lambda$, the next value
of $\omega_1$ is $\lambda/c\le1$. Some other ratio must therefore leave the cube at the next step,
so at step $r$
\[
  t/\lambda<|\omega_t|\le1\qquad\text{for some }t\in\{\mu,\sigma,\nu,\tau\}.
\]
For $t=\mu$ it suffices to cover the positive sign. Indeed $T>0$ gives $c_\nu(X)<c_\mu(X)$ and
hence $\omega_\nu<(\mu/\nu)^r\omega_\mu$. If $\omega_\mu<-\mu/\lambda$, then
$\omega_\nu<-\nu/\lambda$ as well. We cover the remaining cases by boxes. Each probe must give
$Fu>0$ throughout the cube but need only separate the mark from the window on its own box.

\paragraph{Separating cuts.} In row $t$ of the table let $C_t$ be the reconstruction matrix of the
indicated cuts. The vector $v+zs v_t$ admits these cuts for $1\le z\le b$. At the end the first $h$
labels form the same set in both rows, ignoring signs, and the mark has index $j>h$. For integer
lengths this certifies failure as soon as the invariant prefix has length at least $D$
(Section~\ref{sec:cutting}). The last two columns give strict lower bounds on the smallest
coordinate of $C_t^{-1}(v+zs v_t)$ at the two endpoints.

\begin{center}
\small\setlength{\tabcolsep}{4pt}\renewcommand{\arraystretch}{1.2}
\begin{tabular*}{\linewidth}{@{\extracolsep{\fill}}crrlcccrr@{}}
\toprule
$t$ & $s$ & $b$ & Cut sequence & $h$ & $j$ & $m$ & $z=1$ & $z=b$ \\
\midrule
$\mu$ & $-0.3175$ & $1.089$ & \texttt{000100101010011110} & 1 & 5 & 12 & $0.000148$ & $0.000307$ \\
$\sigma$ & $0.02442$ & $1.289$ & \texttt{0001001001110111000010} & 1 & 5 & 10 & $0.000453$ &
$0.000291$ \\
$\nu$ & $0.02$ & $3.5$ & \texttt{00010010110011110} & 1 & 5 & 3 & $0.009918$ & $0.004803$ \\
$\tau$ & $0.00936$ & $1.405$ & \texttt{00010010110011101000110} & 5 & 6 & 10 & $0.000153$ &
$0.000474$ \\
\bottomrule
\end{tabular*}
\end{center}

All decimals are exact rationals. Applying the rules of Section~\ref{sec:cutting} gives the final
bottom row $(-1,-6,2,-3,-4,-5)$ in the first three cases and $(2,5,4,-3,-1,-6)$ in the last. In the
round and all four sequences, every bottom win with $j=6$ has a positive winner. For the length
calculations, use the quadratic eigenvectors of Section~\ref{sec:growth} and, for the cubic roots,
\[
  v_t=(1,6t^2-45t+14,-4t^2+30t-9,-2t^2+15t-4,t^2-7t,t^2-7t+1)^\top.
\]
Isolate $\lambda,\mu,\sigma,\nu,\tau$ between consecutive multiples of $10^{-10}$, with respective
left endpoints $7.1842101291$, $2.6180339887$, $0.5727710447$, $0.3819660112$, $0.2430188260$. The
defining factors change sign across these intervals. Substitution with rational interval arithmetic
gives $\min_i v_i>1/14$, $b^mt>\lambda$ in each row and the two endpoint bounds by applying the
indicated cuts. The coordinates are affine in $z$, so they stay positive throughout the segment.
Reversing the cuts from the positive final lengths verifies all strict comparisons.

\paragraph{One probe per box.} Take $\epsilon=1$ for $t=\mu$ and $\epsilon=\pm1$ otherwise. Since
$b^{-m}<t/\lambda$, the following boxes cover the required ratios, restricting just one coordinate:
\[
  b^{-\ell}\le\epsilon \omega_t\le b^{1-\ell},\qquad 1\le\ell\le m.
\]
On such a box $F$ sends $w=v+\epsilon b^\ell s v_t$ to $v+zs v_t$ with
$z=\epsilon b^\ell\omega_t\in[1,b]$. Thus $C_t^{-1}Fw>0$ on the box, but outside it even $Fw$ need
not be positive. To obtain positivity throughout the cube, prepend $q$ rounds by replacing $w$ with
$A^qw$. Then
\[
  FA^qw=\lambda^q v+\epsilon b^\ell s\,t^q\omega_t v_t.
\]
The first term dominates uniformly for large $q$ since $v>0$ and $t<\lambda$. On the box, removing
the rounds recovers $A^{-q}FA^qw=Fw$, the vector needed for separation. Both positivity conditions
are strict and homogeneous, so they survive normalization and sufficiently accurate rounding.

\paragraph{Integer probes.} Take $q=3$ and $D=10^{10}$. For each of the $12+2(10+3+10)=58$ boxes
set $x=DA^qw/(\mathbf 1^\top A^qw)$, where $\mathbf 1$ is the all-ones column. Take
$u_i=\lfloor x_i\rfloor$ for $1\le i\le5$ and $u_6=D-\sum_{i=1}^5u_i$. We verify the following
uniform bounds for the rounded probes:
\begin{itemize}
  \item $(Fu)_i>57\,000\,000$ on the full cube, in particular at $F=I$;
  \item $(C_t^{-1}A^{-q}Fu)_i>383$ on the corresponding box.
\end{itemize}
To check these bounds, write $\chi$ for the characteristic polynomial of $A$. For each root $a$
form the spectral projector $E_a=Q_a(A)/\chi'(a)$, where $Q_a(Z)=\chi(Z)/(Z-a)$. Then
$F=E_\lambda+\sum_{a\ne\lambda}\omega_aE_a$. For the two tests take $U=I$ and $U=C_t^{-1}A^{-q}$,
respectively. If $d_a=(UE_a u)_i$ and $[l_a,h_a]$ is the allowed interval for $\omega_a$, the exact
minimum of $(UFu)_i$ is
\[
  d_\lambda+\sum_{a\ne\lambda}\min\{l_a d_a,h_a d_a\}.
\]
Refine the five isolating intervals by bisection to consecutive multiples of $10^{-50}$ and use
rational interval arithmetic, keeping the root 1 exact. The 58 normalizing denominators are
positive. Each of the 290 coordinate intervals to be rounded lies between consecutive integers, at
distance greater than $0.0009$ from both. Use the common floor of its endpoints. Compute $Q_a$ by
synthetic division and take the smaller of the two lower endpoints in each minimum. This gives the
bounds above and, from the same projectors, $\max_{i,j}\sum_a |(E_a)_{ij}|<4.315$.

\paragraph{Bounding the scale.} Suppose $c\ge D$. Since $D>\lambda$, the ratios lie in some box.
For its probe $u$ every coordinate of $C_t^{-1}A^{-q}Vu$ is at least $c\ge D$. Reconstruction from
these lengths gives $Xu=A^rVu$, so $Xu$ admits $r+q$ rounds followed by the separating cuts. The
first remaining interval alone covers the window, but the mark lies outside the invariant prefix.
This contradicts success.

Hence $c<D$. The projector bound gives $|F_{i,j}|<5$, so $|V_{i,j}|<5D=M_V$. The first test gives
$Vu=cFu>0$ for every probe.\hfill$\square$

\section{Proof of Theorem~\ref{thm:main}}\label{sec:proof}

\subsection{Undecidability}\label{sec:undecidable}

Replace the multiplication gates of Section~\ref{sec:overview} by the checks of
Section~\ref{sec:multiplication}. If $e\in E$, extend a solution to a witness using one pair $T,L$
for all gates. Take $B=1+\max_i u_i$ and $k=2B+2$. Lemma~\ref{lem:witness} gives an accepting
valuation. Conversely, every accepting valuation encodes a bounded witness.
Lemma~\ref{lem:factorization} gives the cubic bound, so Section~\ref{sec:divisibility} forces every
product to be exact. Hence $e\in E$.

The reduction is computable: only the initial guard varies with $e$. Enumerating valuations and
finite runs in order of total encoding length gives recursive enumerability.
Sections~\ref{sec:reading} and~\ref{sec:verifier} give the graph in item~\ref{itm:graph} of
Theorem~\ref{thm:main}. Lemma~\ref{lem:witness} and Lemma~\ref{lem:tree} give item~\ref{itm:tree}.

The reduction and the valuation algorithm work for any fixed Diophantine representation of $E$. The
NP-hardness and the gap in item~\ref{itm:complexity} use a particular choice of $E$ and its
representation (Section~\ref{sec:difference}).

\subsection{Checking a Given Valuation}\label{sec:valuation}

A valuation encodes at most one tuple. We check the encoded auxiliary fields as well as the claimed
products. Compute $k=R'-G$ and the phase $a$ of Lemma~\ref{lem:witness}. Compute $B,Q$ as in
Section~\ref{sec:subtraction} and reject unless both are positive integers. Recover
$u_i=\rho_{(i,+)}$ and check $0\le u_i<B$, $\rho_{(i,-)}=-u_i$, $u_0=e$ and $u_1=1$. Reconstruct
$X$ from its five fields. Check the affine constraints, including $X\ge0$, $T>0$ and the length
bounds, and test divisibility by taking remainders.

\paragraph{Orbit counting.} The six pieces of the exchange are increasing or decreasing isometries
between integer intervals. Agol, Hass and Thurston~\cite[arXiv v2, Sect. 4, Theorem 12]{aht} give a
polynomial-time algorithm for counting the orbits of such pairings. For a window test, add the
translation pairing $[0,D-1)\to[1,D)$ to join all window positions. Adding a singleton pairing from
the mark to position zero leaves the count unchanged exactly when the original orbit met the
window. For the quasi-linear bound we instead use the common exponent from
Lemma~\ref{lem:factorization}, which also gives the cubic bound needed for multiplication.

\paragraph{Estimating the common exponent.} Let $m$ be the bit length of $T=T(X)$, $b$ that of
$T(A^m)$ and $\alpha=\log_2\mu$. If all probes pass, Section~\ref{sec:residual} gives
$T<\Gamma\mu^r$ and $\mu^r\le J_*T$ with $\Gamma<2^{39}$ and $J_*<2^{77}$. Thus
$m-40<r\alpha<m+77$. Also $T(A^m)/\mu^m=(1-\mu^{-2m})/\sqrt5$ increases from $1/\mu>1/3$ and stays
below 1. Hence $|b-m\alpha|<2$, and $b\ge m$ since $T(A)=1$ and successive terms grow by a factor
greater than $\mu>2$. Consequently
\[
  \left|r-\frac{m^2}{b}\right|\le\frac{|r\alpha-m|+(m/b)|b-m\alpha|}{\alpha}<79.
\]
Compute $A^m$ exactly, without evaluating logarithms. Allowing for rounding down, a search radius
of 81 around $\lfloor m^2/b\rfloor$ suffices whenever all probes pass. Try the nonnegative integers
$j$ in this interval in decreasing order. Compute $V=A^{-j}X$ for the first candidate and replace
$V$ by $AV$ at each step to $j-1$. Stop at the first $V$ whose entries have absolute value at most
$M_V$ and for which every $Vu$ is positive. Reject if none exists.

Lemma~\ref{lem:factorization} guarantees such a matrix if all probes pass. For \emph{any} such $V$,
the $j$ rounds from $Xu$ to $Vu$ are legal and preserve the answer to each orbit test. The first
such matrix therefore suffices. For each probe, follow the mark on lengths $Vu$ until it hits the
truncated window of Section~\ref{sec:cutting} or returns to its starting position. Accept if every
probe hits the window. Each test takes at most $6DM_V=3\cdot10^{21}$ moves since each length is at
most $DM_V$. This bound is independent of the input, whereas the accepting run can have length
$\Theta(G)$ even at fixed $e,k$ (Section~\ref{sec:synthesis}).

\paragraph{Bit complexity.} Even on rejecting inputs, $m=O(\ell)$ and $b=\Theta(m)$. The two matrix
powers therefore have exponents of magnitude $O(\ell)$. Compute them by repeated squaring,
recursively halving the exponent. Since $\det A=1$, both $A$ and $A^{-1}$ are fixed integer
matrices. At exponent $j\ge0$ their powers have $O(j+1)$-bit entries. Summing over geometrically
decreasing sizes gives $O(\ell^2)$ bit operations with schoolbook arithmetic and $O(\ell\log\ell)$
with fast multiplication.

The remaining checks, including the updates $V\leftarrow AV$, take a constant number of operations
on $O(\ell)$-bit integers. Harvey and van der Hoeven~\cite[author version, Theorem 1.1 and p.
2]{hvh} give $O(n\log n)$ time for $n$-bit multiplication and division to $n$ significant bits on a
multitape Turing machine. For positive integers $x,y$ of at most $n$ bits, approximating $x/y$ to
$n+2$ significant bits gives absolute error below one. Round the approximation down to $q$ and
compute $s=x-yq$. If $s<0$, decrement $q$; if $s\ge y$, increment it. Adjusting $s$ accordingly
gives the exact remainder.

\subsection{Checking a Given Difference}\label{sec:difference}

For fixed $e$, the feasible differences form a possibly empty final segment of the positive
integers. Indeed, by Lemma~\ref{lem:witness} a witness $\mathbf u$ fits exactly when
$B=\lfloor k/2\rfloor-1>\max_i u_i$, or equivalently $k\ge2\max_i u_i+4$. For $e\in E$, minimizing
this threshold over all witnesses gives $\kappa(e)$.

For the joint input $(e,k)$ with $k>0$, reject if $B\le0$. Otherwise Lemma~\ref{lem:witness} lets
us guess $0\le G<P_k$ and apply Section~\ref{sec:valuation} to $(e,G+k,G)$. Since $P_k$ is twice
the product of a fixed number of moduli of size $O(k)$, the guess takes $O(\log(1+k))$ bits. This
proves membership in NP.

For hardness, add nonnegative slack to a quadratic equation. Zero slack will allow a polynomially
bounded difference, whereas positive slack will force an exponential one. Fix an r.e.-complete set
$\mathcal D\subseteq\mathbb N$ containing all even numbers.

Encode triples $(\alpha,\beta,\gamma)\in\mathbb N^3$ by
$e=1+\langle\langle\alpha,\beta\rangle,\gamma\rangle$, where $\langle a,b\rangle=(a+b)^2+a$. The
pairing is injective since $\lfloor\sqrt{\langle a,b\rangle}\rfloor=a+b$. Let $E$ consist of the
codes whose triples admit a solution over $\mathbb N$ to
\[
  \alpha\xi_1^2+\beta\xi_2+z=\gamma,\qquad \rho=ez,\qquad z\in\mathcal D,\qquad w=2^\rho.
\]
Apply~\cite[p. 3]{matijasevic} only to the last two conditions, viewed as a relation on
$(z,\rho,w)$. Keep $w$ as a field and impose the pairing and the first two equations explicitly.
With $\rho=ez$ outside the relation, its three arguments at zero slack are independent of $e$. For
$\alpha=\beta=0$ we have $e=1+\gamma^2$ and $z=\gamma$, so $1+\gamma^2\in E$ exactly when
$\gamma\in\mathcal D$. Thus $E$ is r.e.-complete.

\paragraph{The gap.} Every witness with $z>0$ requires $B>w\ge2^e$, hence $k>2^e$. If zero slack is
possible, take $\xi_1,\xi_2\le\gamma$ (zero for an absent term) and fix an auxiliary witness for
$(z,\rho,w)=(0,0,1)$. Before replacing multiplication gates we thus have a polynomial bound
$m=m(e)\ge2$ on all wire values.

Take $X=A^r$ with $T,L/T\ge2m$. These quantities grow as $\mu^r$ and $(\lambda/\mu)^r$,
respectively, so $r=O(\log m)$ suffices. Then $(T+g_1)g_2\le2Tm\le L$ at every gate. The entries of
$A^r$ grow at most exponentially in $r$, so these entries and all products $z'=Tg_2$ are
polynomially bounded in $e$. Thus the same witness fits every $B\ge B_0(e)$ for a fixed polynomial
$B_0$ with positive integer coefficients. Set $K(e)=2B_0(e)+2$. For each $e\in E$ either $K(e)$ is
feasible or every feasible difference exceeds $2^e$.

\paragraph{The reductions.} By Manders and Adleman~\cite[Berkeley report, Theorem 1]{ma}, deciding
solvability of $a\xi_1^2+b\xi_2=c$ over $\mathbb N$ for binary $a,b,c\in\mathbb N$ is NP-complete.
Let $e$ encode $(2a,2b,2c)$. Doubling guarantees reachability: $\xi_1=\xi_2=0$ and
$z=2c\in\mathcal D$ give a solution. Zero slack is possible exactly for yes-instances.

Choose $e_0$ such that $K(e)<2^e$ for $e\ge e_0$. For the finitely many triples with smaller codes,
hardwire their answers and substitute fixed large yes- or no-instances accordingly. On
yes-instances $K(e)$ is feasible; on no-instances every feasible difference exceeds $2^e$. Output
$e$ for the promise problem and $(e,K(e))$ for feasibility. Both reductions take polynomial time
without writing down $2^e$.\hfill$\square$

\section{Parameter Differences and Reachability}\label{sec:parameters}

For a given $k>0$, synthesis asks for all accepting valuations on the line $R'=G+k$. Bounding the
least $G$ whenever a solution exists lets us quantify the cost of forcing the parameters close together.

\subsection{Synthesis at a Fixed Difference}\label{sec:synthesis}

For a positive integer $k$ define the \emph{section}
\[
  S_k=\{N\in\mathbb N:(R',G)=(N+k,N)\text{ is an accepting valuation}\}.
\]
A positive integer $P$ is an \emph{eventual period} of $S_k$ if $N\in S_k\iff N+P\in S_k$ for all
sufficiently large $N$. Write $\pi(k)$ for the least such period, when it exists. The \emph{onset}
$t(k)$ is the least $t\in\mathbb N$ for which this equivalence holds with $P=\pi(k)$ for all $N\ge t$.

\paragraph{The fixed template.} Fix an input $e$ of Theorem~\ref{thm:main}. By
Lemma~\ref{lem:witness} each nonempty section is periodic from zero with period $P_k=2\prod_jm_j$
and hence unbounded. For fixed $e,k$, the first read of an accepting run takes
$\lfloor Q/m_{(0,-)}\rfloor$ blocks. This linear lower bound and the tree bound give a run length
of $\Theta(G)$, exponential in the input bit length despite the $O(\ell\log\ell)$ acceptance test
of Section~\ref{sec:valuation}.

In fact, $P_k$ is the least eventual period of every nonempty section. Any eventual period $P$
gives an infinite arithmetic progression of step $P$ in the section. Since $a$ is fixed and
$Q=(G+a)/2$ is integral, $P$ is even and successive values of $Q$ differ by $P/2$.

Suppose these values of $Q$ have representatives modulo $m$ in a common interval shorter than
$m/2$. Successive differences between representatives are congruent to $P/2$ modulo $m$ and lie in
$(-m/2,m/2)$. Thus all differences are equal, and boundedness of the representatives forces them to
be zero. It follows that $m\mid P/2$. In~\eqref{eq:residues} the representatives for each $j$ span
at most $B-1<m_j/2$. Pairwise coprimality gives $P_k\mid P$ and hence $\pi(k)=P_k$.

\paragraph{General automata.} We now allow all guards and reset sets of Section~\ref{sec:automata},
with either clock testable against either parameter. Let $n$ be the number of locations. We allow a
\emph{one-shot input} $Y_C$, $C\in\mathbb N$, as the sole outgoing edge of a non-target initial
location that cannot be revisited. Set $\iota=1$ if this edge is present and $\iota=C=0$ otherwise.
Let $n_0=n-1-\iota$ count the locations other than the target and the optional input source. Let
$M\ge1$ be an integer bounding all other numerical constants. Put $\Phi(n,M)=\min\{n,(Mn^2)^{1/3}\}$.

\begin{theorem}\label{thm:periodicity}
Given a two-clock, two-parameter automaton and a positive integer $k$, one can compute an
ultimately periodic representation of $S_k$. Its onset and least eventual period satisfy
\[
  t(k)\le C+O(n^2(M+k)^2),\qquad \pi(k)\le (2nM)^r(1+k)^{r_+},
\]
where, for $F_M(q)=(2q/3)\sqrt{2q/M}$, the exponents $r,r_+$ are the largest nonnegative integers
satisfying the respective bounds
\[
  \max\{r,F_M(r)\}\le 2n_0,\qquad \max\{3r_+-1,r_++F_M(r_+)\}\le 2n_0.
\]
In particular, $r_+\le r=O(\Phi(n,M))$.

The onset beyond $C$ and the degree in $k$ of the period bound are tight up to absolute constant
factors. For every sufficiently large $n$ and every $M\ge1$, separate examples with at most $n$
locations attain
\begin{itemize}
  \item $t(k)=C+\Omega(n^2(M+k)^2)$ for every $k\ge1$, with or without the input edge;
  \item $\pi(k)=\Theta_{n,M}(k^q)$ for some integer $q=\Omega(\Phi(n,M))$ as $k\to\infty$, with $t(k)=0$.
\end{itemize}
The period example needs no one-shot input. It uses private parameters, and each edge tests one
clock for equality and resets only that clock. It satisfies the branching and run conditions of
Theorem~\ref{thm:main} and retains both time bounds for checking a given valuation.
\end{theorem}

\begin{proof}[Proof sketch]
Let $N=G$. After a reset of $x$, place $(0,w)$ at height $w$ in the first row, so a double reset
gives height zero. After a reset of $y$ alone, place $(w,0)$ at height $N-w$ in the second row.
This reflection makes jumps between resets translation invariant away from the ends. Increasing $N$
lengthens a strip of identical levels. Cut paths at exterior visits. Each excursion into the strip
either returns to the same end or crosses the strip.

Represent height by the head position of a two-way automaton on a unary input. Project each
exterior endpoint of an excursion to the corresponding end of the strip. For fixed controls and
exterior endpoints, jump legality depends only on direction and distance capped at $J=O(M+k)$. One
chain of $J$ unit steps per source and direction, with a loop at the end, suffices. In each
strongly connected component of this $O(nJ)$-state graph take the gcd of the nonzero absolute cycle
weights, or 1 if there are none. The lcm of these gcds is a common eventual period. Once the strip
height exceeds a quadratic threshold in the state count, the results of Mereghetti and
Pighizzini~\cite[Theorem 2.9 and Lemma 3.1]{mp} let us transfer a crossing to any strip whose
height exceeds the threshold and agrees with the original height modulo this period.

To bound the degree, count original controls rather than unit steps. In each component with gcd
greater than one, choose a simple cycle of nonzero weight. Changing any jump weight by one without
changing its endpoint controls would give two closed walks of consecutive weights, forcing the gcd
to be one. This restricts the cycle weight, up to sign, to $ak+b$ with $a\ge0$. Only switches
between rows contribute to $a$, and they balance in the two directions. A cycle thus needs at least
$2a+|b|/M$ controls. The product of the absolute weights, one factor per distinct pair $(a,b)$, is
a multiple of the common period. Assigning the pairs to unit squares bounds the number of factors
by $r$ and the number with positive slope by $r_+$ (Appendix~\ref{app:periodicity}).
Appendix~\ref{app:construction} gives the matching examples.
\end{proof}

\paragraph{Uniform boundedness.} It is undecidable whether $\pi(k)$ is bounded over all $k>0$ for a
given automaton. Consider the template of Theorem~\ref{thm:main} on input $e$. If $e\notin E$, all
sections are empty and $\pi(k)=1$. Otherwise every sufficiently large $k$ is feasible, so
eventually $\pi(k)=2\prod_jm_j$, with each factor growing linearly in $k$.

\subsection{How Close Can the Parameters Be?}\label{sec:close}

Every nonempty section contains a value below $t(k)+\pi(k)$: otherwise we could subtract a period
from its least element. Requiring $0<k<G^{1/d}$ on all accepting valuations forces even the least
element above $k^d$. Comparing the two bounds limits how large $d$ can be if reachability is to
remain undecidable.

\begin{theorem}\label{thm:locations}
Fix integers $d,M\ge1$. Consider two-clock, two-parameter templates with the one-shot input
$Y_{2e+1}$ of Theorem~\ref{thm:main} and all other numerical constants fixed and at most $M$.
Require that for every input $e$, all accepting valuations satisfy $0<R'-G<G^{1/d}$. Among such
templates for which reachability is undecidable as a function of $e$, the minimum number of
locations is, uniformly in $d,M$,
\[
  \Theta\!\left(d+\frac{d^{3/2}}{\sqrt M}\right).
\]
The lower bound allows the full model of Section~\ref{sec:automata} after the input edge. For
$d\ge3$ we obtain
\[
  n\ge\max\left\{\frac{3(d+1)}2,\ 2+\frac d2+\sqrt{\frac{2d^3}{9M}}\right\}.
\]
For fixed $d,M$ the matching construction retains all conclusions of Theorem~\ref{thm:main},
including the gap in item~\ref{itm:complexity}, except that nonbranching edges may use fixed
constants up to $M$. The minimum is therefore $\Theta(d^{3/2})$ when the only fixed constant is 1
and $\Theta(d)$ when $M$ is of order $d$.
\end{theorem}

\begin{proof}
Set $C=2e+1$ and take $r_+$ from Theorem~\ref{thm:periodicity} with $\iota=1$. Every nonempty $S_k$
contains a value $N$ satisfying
\[
  k^d<N\le C+A_{n,M} k^{\max(2,r_+)}
\]
for a computable constant $A_{n,M}$. If $d>\max(2,r_+)$ this gives $k<C+A_{n,M}$ after division by
$k^{\max(2,r_+)}$. Theorem~\ref{thm:periodicity} would then decide reachability by testing finitely
many differences. Hence $d\le r_+$ for $d\ge3$. Substituting $n_0=n-2$ into the two bounds on $r_+$
gives the claimed inequality. For $d=1,2$ the asymptotic lower bound follows from $n\ge2$.

For the upper bound, a large period alone cannot exclude small representatives. We add residue
tests to the template of Theorem~\ref{thm:main} and interpolate at the roots of the linear
polynomials defining the moduli. The signs of the interpolation terms force $G>k^d$. Conversely,
each base witness gives two integer polynomials, one for each of two choices of an auxiliary field.
At every sufficiently large radix at least one choice passes, and its polynomial realizes the
required residues. Appendix~\ref{app:construction} implements the $O(d)$ new tests with
$O(1+\sqrt{d/M})$ locations each.
\end{proof}

\paragraph{Minimum representatives.} In the construction attaining the upper bound, the period and
the first accepting value have different growth rates.

\begin{corollary}\label{cor:minima}
There is an absolute integer $d_0\ge1$ with the following properties. Fix $d,M\ge1$ and the
template constructed for Theorem~\ref{thm:locations}, and put $p=\max\{d,d_0\}$. For each input $e$
the feasible differences form a possibly empty final segment. On a nonempty segment $t(k)=0$ and
$\pi(k)=\Theta_{d,M}(k^{d+1+d_0})$ as $k\to\infty$.
\begin{itemize}
  \item Given $e$ and one feasible difference, we can compute a finite description of $k\mapsto\min S_k$ on the entire feasible segment. It is eventually a quasi-polynomial with computable threshold, modulus and coefficients. Every constituent polynomial has degree exactly $p$.
  \item Given only $e$ and a positive integer $L$, we can compute all $k>0$ with $S_k\cap[0,Lk^p]\ne\varnothing$ as a possibly empty finite union of infinite arithmetic progressions, together with $\min S_k$ at every such $k$.
  \item For every fixed unbounded computable $f:\mathbb N\to\mathbb N$, reachability subject to $G\le f(k)k^p$ is r.e.-complete.
\end{itemize}
\end{corollary}

\begin{proof}[Proof sketch]
Appendix~\ref{app:construction} gives the feasible segment and the periods of its sections. A
budget on $G/k^p$ bounds all fields of a minimizing witness, leaving only finitely many candidate
polynomials. For any two candidates, their coefficients determine their order from the first
difference at which both apply. One feasible difference supplies a budget valid throughout the
segment (Appendix~\ref{app:minima}). Every unbounded $f$ exceeds this budget somewhere on the
segment, so the last constraint preserves exactly the yes-instances.
\end{proof}

For $d\ge d_0$ this separates constant from unbounded computable factors above the lower bound $G>k^d$.

\section{Conclusion}\label{sec:conclusion}

Two clocks and two parameters suffice for undecidability in discrete time. Reducing either count to
one restores decidability. On the fixed graph of Theorem~\ref{thm:main}, every run from the initial
configuration terminates, yet reachability given $e$ alone is r.e.-complete. Given $e$ and $k>0$,
deciding whether some accepting valuation satisfies $R'-G=k$ is NP-complete. Given $e$ and both
parameter values, we can check acceptance in $O(\ell\log\ell)$ bit operations for total input
length $\ell$.

The factorization $X=A^rV$ serves both the reduction and the algorithm. It bounds the error that
the divisibility tests must detect and lets us check all orbits on permutations of bounded size,
even when the accepting run is exponentially long.

For arbitrary two-clock, two-parameter automata, fixing a positive difference permits exact
synthesis. The growth of the least eventual period determines, up to constant factors, how many
locations are needed to force the parameters close together while retaining undecidability. Whether
these periods are uniformly bounded over all positive differences is itself undecidable.

\clearpage
\appendix
\section{Input Constants and Positive Delays}\label{app:constants}

The reduction of Theorem~\ref{thm:main} also works if the semantics forbids zero delays, since
every delay on an accepting run is strictly positive. If the graph may vary with $e$, a chain of
$2e+1$ copies of $Y_1$ can replace the input edge.

For the optimality claims of Section~\ref{sec:main}, fix the graph and allow zero delays as in
Section~\ref{sec:automata}. Require that for every input and valuation, every accepting run has
strictly positive delays. Retain the private parameters, equality tests and resets of
Theorem~\ref{thm:main}, with unrestricted branching and ambiguity. The non-target initial location
cannot be revisited and has a single outgoing edge $Y_C$. Only $C$ varies with the positive integer
input $e$.

Fix the path and valuation of an accepting run. Since each clock resets exactly when tested, its
test times are successive sums of its own bounds. Write these times as $s_i$ for $x$ and $C+t_j$
for $y$, with $t_0=0$ for the input. The path is executable exactly when the two lists, interleaved
in path order, form a nondecreasing sequence.

\paragraph{Adjacent thresholds.} If the path tests $x$, the order depends on how $C$ compares with
the thresholds $s_i-t_j$. Strict positivity gives $s_1>C$, so there is at least one threshold above
$C$. Moving $C$ to the nearest threshold above it, or to the nearest below it if one exists,
reverses no comparison but creates a tie. The same path would then accept with a zero delay.
Neither adjacent threshold can therefore be a valid input value.

\paragraph{Unit slope.} For $C=e+c$ with fixed $c\ge0$, the nearest upper threshold is always a
valid input value. Hence an accepting path can test only $y$. It suffices to set $G=1$ and check
for a path testing only $y$ against positive bounds.

\paragraph{No other positive constant.} Let $C=2e+1$ and forbid all other positive numerical
constants. Every accepting path must consist of the input edge alone. Indeed, suppose an accepting
path continues after the input. It cannot test against zero. If it tests only $y$, setting $G=0$
gives a tie. Otherwise the thresholds are
\[
  iR'-jG\qquad(1\le i\le m_x,\quad 0\le j\le m_y),
\]
where $m_x,m_y$ count the respective tests after the input. We seek an odd adjacent threshold
greater than 1. Multiply $R',G,C$ by the same even integer larger than $m_x+m_y$. The scaled $C$
serves only as a reference point. All strict gaps among the thresholds and $C$ now exceed
$m_x+m_y$. Thus increasing $R'$ by one or, if $m_y>0$, decreasing $G$ by one preserves all strict
comparisons. For $m_y>0$ both parameters are positive, so among equal thresholds a larger $i$
entails a larger $j$ and conversely. The two perturbations therefore break ties in the same order.
For $m_y=0$ there are no ties.

The adjacent index pairs are thus independent of the perturbation. If the nearest upper threshold
has two even indices, halving both gives another threshold strictly between half the scaled $C$ and
the nearest upper threshold. By adjacency this new threshold lies below the scaled $C$. The nearest
lower threshold then exceeds 1. If its indices were also even, the midpoint of the index pairs
would give a threshold strictly between the neighbors. Hence some adjacent threshold greater than 1
has an odd index. Choose the unit increase in $R'$ for odd $i$ or the unit decrease in $G$ for odd
$j$. The chosen threshold becomes odd, so taking it as the new input constant gives an accepting
run with a tie, a contradiction.\hfill$\square$

\section{Periodicity at a Fixed Difference}\label{app:periodicity}

Fix $k>0$ and write $(R',G)=(N+k,N)$. If the initial location is the target or the one-shot input
leads directly to it, then $S_k=\mathbb N$. Otherwise make the target a sink and reset both clocks
on entry. Execute the input edge, if present, and delete its source and incident edges. We may take
$M$ to be the maximum of 1 and the remaining numerical constants since the bounds are nondecreasing
in $M$.

\paragraph{Between resets.} Form a graph whose vertices record the starting configuration and
configurations just after a reset. Each edge represents zero or more reset-free transitions
followed by one transition that resets at least one clock. A vertex has a control (location and
row) and a height $h$:
\[
  (0,w):\ h=w,\qquad (w,0):\ h=N-w.
\]
A reset of $x$ alone gives the first row and a reset of $y$ alone the second, even when $w=0$. Use
the first row after a double reset. Use primes for the destination and put $\Delta=h'-h$.

Put $J=k+M+2$ and suppose $N\ge C+8J$. At fixed $N,k$ all guards have numerical bounds. Cap $w$ at
$S=N+k+1$ as in~\cite[Sect. 6.1]{bo}: until reset, values at least $S$ exceed all remaining bounds.
Start at height $N-C$ on the second row after $Y_C$, or at height zero on the first row without it.

At elapsed time $t$ since the last reset the clocks read $t,w+t$ in the order specified by the row.
The breakpoints $p,p-w$ for $p\in\{0,\ldots,M,N,N+k\}$ partition the nonnegative integer times into
cells: singletons at nonnegative breakpoints, nonempty gaps between them and a final ray.

Start at the current location at time zero. In each cell, close the set of reachable locations
under enabled reset-free edges. Waiting carries this set to the next cell. A reset enabled from
this closure can fire anywhere in the cell: the guards are constant there and zero delays let all
transitions in the cell occur at the chosen time.

For a single reset the following table gives the required firing time $t$ and the relation used to
express it in height coordinates.

\begin{center}
\small\setlength{\tabcolsep}{4pt}\renewcommand{\arraystretch}{1.2}
\begin{tabular*}{.99\linewidth}{@{\extracolsep{\fill}}cccccc@{}}
\toprule
Source & Reset & Destination & $t$ if $w'<S$ & $t$ if $w'=S$ & Height relation \\
\midrule
$(0,w)$ & $x$ & $(0,w')$ & $w'-w$ & $\ge S-w$ & $w'-w=\Delta$ \\
$(0,w)$ & $y$ & $(w',0)$ & $w'$ & $\ge S$ & $w+w'=N-\Delta$ \\
$(w,0)$ & $x$ & $(0,w')$ & $w'$ & $\ge S$ & $w+w'=N+\Delta$ \\
$(w,0)$ & $y$ & $(w',0)$ & $w'-w$ & $\ge S-w$ & $w'-w=-\Delta$ \\
\bottomrule
\end{tabular*}
\end{center}

A double reset always goes to $(0,0)$ on the first row. It suffices that some cell enables the reset.

\paragraph{The strip.} Give all heights in $I=[3J,N-C-3J]$ the same label, \emph{interior}. Label
each exterior height by its side and distance from $I$. For fixed controls the two labels and
$\Delta$ clipped to $[-J,J]$ determine whether an edge exists, independently of $N$.

To order the breakpoints and detect nonempty gaps, compare $w$ with differences of bounds adjusted
by at most one. Testing the firing time also compares $w'$ and either $w'-w$ or $w'+w$ with bounds.
In height coordinates every test, including the cutoff, compares one of $0,h,h',\Delta$ with $jN+b$
for integers $j,b$ with $|b|<J$.

Single-height tests are constant throughout $I$. The exterior offsets from 0 on the left and $N$ on
the right lie in $[-J,3J-1]$ and $[-C-3J+1,J]$, respectively. For two exterior endpoints,
substituting these offsets leaves a constant term of magnitude at most $C+7J<N$, including $b$, so
the labels suffice. If either endpoint is interior, $|\Delta|\le N-2J$. Only comparisons with $j=0$
can then distinguish displacements, and clipping preserves them.

\paragraph{Excursions.} Both start and target are exterior. Cut a path at every exterior visit.
Each piece is a direct edge or an \emph{excursion} with one or more intermediate vertices, all
interior. The exterior vertices and direct edges are independent of $N$. For each ordered pair of
exterior vertices, including equal pairs, we ask whether an excursion joins them.

Translate $I$ to $[0,H]$, where $H=N-C-6J$. Introduce distinct source and sink controls for the
chosen pair at the corresponding ends. Allow only jumps from the source to interior controls,
between interior controls and from interior controls to the sink. For a terminal jump let $r$ be
the exterior distance to $I$ and $z$ the interior distance from the corresponding end. The
projected jump moves a distance $z$. Test the original displacement $r+z$ at a left source or right
sink and $-(r+z)$ at a right source or left sink. In particular a stationary projected move ($z=0$)
still tests a nonzero displacement $\pm r$. Since $r$ is fixed, direction and $\min(z,J)$ suffice.

\paragraph{Unit moves.} Represent heights $0,\ldots,H$ by the ordinary cells of a unary input of
length $H+1$ to a two-way nondeterministic automaton~\cite[Sect. 2.1]{mp}. Forbid visits to the
endmarkers. The query specifies both terminal configurations, including their head positions.

At the source and each interior control, attach one chain of $J$ steps per direction
$\epsilon\in\{-1,1\}$. Each step has weight $\epsilon$, as does a loop at the last state. After
$z>0$ steps the chain records $j=\min(z,J)$. For interior jumps, allow stationary exits from state
$j$ to the controls permitted for displacement $\epsilon j$. Use direct stationary edges for
displacement zero. For a terminal jump, use the sign specified above and the original distance
capped at $J$: $\min(r+j,J)$ for a chain exit and $\min(r,J)$ for a direct stationary edge. The
motion is monotone, so the jump fits if and only if its endpoints do. The state count is at most $s=(2n+2)(2J+1)$.

\paragraph{A common period.} As in the proof of~\cite[Theorem 3.5]{mp}, take the state graph on the
unary letter without height restrictions. For each strongly connected component $U$, let $g_U$ be
the gcd of the nonzero absolute weights of its simple cycles, or 1 if there are none. Put
$\Pi=\operatorname{lcm}_U g_U$. Changing the exterior pair changes only exits from the source or
its chains and edges entering the sink. None lies on a cycle, so all pairs give the same $\Pi$.

\paragraph{Changing the height.} Let $H,H'\ge6s^2$ with $H'\equiv H\pmod{\Pi}$. We show that every
terminal query has the same answer at both heights. By the U-turn lemma~\cite[Lemma 3.1]{mp}, a
path returning to its starting cell from one side can be replaced by a path on that side with the
same endpoint states that stays within $s^2$ cells of the start. This settles same-end queries.

For a crossing, reflect if necessary to go from 0 to $H$. Reflection negates weights and preserves
the gcds. Cut at the first visit to $s^2$ and the last visit to $H-s^2$. Keep the first piece fixed
and translate the last by $H'-H$; each stays within $s^2$ of its own end. Between the cut states we
need a walk of weight $H'-2s^2$.

The margins of $s^2$ cells let us search in the unrestricted state graph. Translate the two cuts
$s^2,H'-s^2$ by the same offset into a longer unary tape, leaving enough room on both sides to
realize the chosen walk. Each maximal detour below the lower cut or above the upper cut starts and
ends at that cut, since steps have magnitude at most one. Apply the U-turn lemma to each detour and
undo the translation. The resulting walk stays inside $[0,H']$.

The old middle walk has weight $H-2s^2\ge4s^2$. Removing simple cycles leaves a simple path of
absolute weight less than $s$, so some removed cycle has positive weight. Choose a vertex $v$ on
it. The gcd $g$ of its component is at most the cycle weight, hence at most $s$.

Split the original middle walk at $v$. In each half, track the weight modulo $g$ and delete cycles
in the product of the state graph with this residue counter. Each half now has fewer than
$sg\le s^2$ steps, preserving both endpoints and the weight modulo $g$. The shortfall from
$H'-2s^2$ exceeds $2s^2$ and is divisible by $g$ since $g\mid\Pi\mid(H'-H)$. The strongly connected
component of $v$ contains a positive cycle and uses weights in $\{-1,0,1\}$. Thus~\cite[Theorem
2.9]{mp} supplies a closed walk at $v$ of exactly the missing weight. Insert it between the halves
and apply the margin argument. Interchanging $H,H'$ proves the converse.

\paragraph{Recovering the least period.} Since $H=N-C-6J$, the exterior graph including excursions
repeats with period $\Pi$ from $T_0=C+6J+6s^2$ onwards. For $0\le N<T_0+\Pi$ test reachability with
the clocks capped at $1+\max\{C,M,N+k\}$, including when $N<C$. The least cyclic period of the
membership word on $[T_0,T_0+\Pi)$ is $\pi(k)$: any eventual period preserves this word by
considering sufficiently late copies. Scan backwards from $T_0-1$ until membership at $N$ differs
from membership at $N+\pi(k)$. The onset is $N+1$, or zero if there is no mismatch.

\paragraph{Cycle weights.} In each component $U$ with $g_U>1$ choose a simple cycle of nonzero
weight. It avoids both terminals and the last state of every chain, since a unit loop would give
$g_U=1$. Contract each chain segment, including its stationary exit, to a single jump. The cycles
remain simple and disjoint, with unchanged weights, and together use at most $2n_0$ original
controls. The lcm of their absolute weights is divisible by $\Pi$.

Every selected jump weight $\Delta$ is \emph{isolated}: $|\Delta|<J$ and neither adjacent weight is
allowed between the same controls. The strict bound follows from avoiding the chain end. If an
adjacent weight were allowed, the two jumps followed by the same return path would give closed
walks in $U$ of consecutive weights, both divisible by $g_U$.

Since $H\ge2J$, choose a source height at least $J$ from both ends of $I$. All displacements of
magnitude at most $J$ stay in $I$. For fixed controls, displacements with firing times in one cell
are either all allowed or all forbidden. Since $3J\le w,w'\le N-3J$, the nonnegative breakpoints in
order are $0,\ldots,M,N-w,N+k-w,N,N+k$.
\begin{itemize}
  \item On the same row $w+t=w'$, so $t=\pm\Delta$. The integers $M<t<J$ all lie in one gap and give at least two consecutive weights. An isolated weight has magnitude at most $M$.
  \item On switching rows $t=w'$, so only the comparisons of $w+t=N\pm\Delta$ with $N,N+k$ matter. Up to reflection, the three open gaps in $(-J,J)$ cut by $0,k$ contain $J-1,k-1,M+1$ integers. An isolated weight is therefore 0 or a signed $k$, with the sign determined by the direction of the switch. Only for $k=2$ does the middle gap contain a single integer, giving the additional possibility of a signed unit.
\end{itemize}
Pair the switches in opposite directions on a contracted cycle of length $\ell$. Each pair
contributes $0$ or $\pm k$ for $k>2$, and at most $2\le2M$ in absolute value for $k\le2$. Up to
sign the cycle weight is therefore $ak+b$, with $a\ge0$ and $b>0$ if $a=0$. For $k\le2$ take $a=0$.
Otherwise at least $2a$ switches are needed, and only same-row jumps contribute to $b$. In either case
\[
  2a+\lceil |b|/M\rceil\le\ell.
\]
\paragraph{Counting factors.} Keep one cycle per distinct pair $(a,b)$. This preserves the lcm of
the absolute weights. Put $v=\lceil |b|/M\rceil$. Assign the pair to the unit square
$[i,i+1)\times[j-1,j)$ with $(i,j)=(2a,v)$ for $b>0$ and $(2a-1,v+1)$ otherwise. These squares lie
in the nonnegative quadrant since $a=0$ implies $b>0$. Each square has multiplicity at most $M$:
$i$ fixes $a$ and the sign case, and $j$ fixes $v$. The integral of $x+y$ over a square is $i+j=2a+v\le\ell$.

For $q$ such squares, the integral of $x+y$, counting multiplicity, is at least $F_M(q)$. Indeed,
put $R=\sqrt{2q/M}$. Filling the triangle $x+y\le R$ in the nonnegative quadrant to density $M$
gives the same mass $q$ at minimum cost: any mass outside costs at least $R$ per unit, and any
deficit inside costs at most $R$ per unit to fill. The integral for the triangle is $M\int_0^R t^2\,dt=F_M(q)$.

Thus $q$ distinct pairs require at least $\max\{q,F_M(q)\}$ controls. The squares for $a>0$ start
at $x\ge1$, so translating them one unit left shows that $z$ such pairs require at least $z+F_M(z)$
controls. They also require at least $3z-1$, since only $(1,0)$ can use just two controls. Hence
$q\le r$ and $z\le r_+$. Each absolute weight is at most $2nM$ for $a=0$ and $2nM(1+k)$ otherwise.
Bounding the lcm by the product gives $\pi(k)\le\Pi\le(2nM)^r(1+k)^{r_+}$.

\section{Matching Bounds and Close Parameter Values}\label{app:construction}

\paragraph{Onset.} Write $N=G$ and $k=R'-G>0$. The word $Y_G X_{R'} X_M$ takes $(0,w)$ to
$(0,w+k+M)$ whenever $w\le N$. For $u\ge1$ put $\mathsf{Step}=(Y_G X_{R'} X_M)^u$ and use
\[
  \mathsf{Step}^*(\mathsf{Step}\,X_1)^* Y_G X_0.
\]
The loops add $c=u(k+M)$ and $c+1$, respectively. The final $Y_G X_0$ succeeds exactly at $w=N$,
with both delays zero. Thus $S_k$ consists of the nonnegative integer combinations of $c,c+1$: if
the sum is $N$, all intermediate values are at most $N$. The two-generator Frobenius
formula~\mbox{\cite[p.~1980]{mp}} gives the last missing value $c(c-1)-1$, so $t(k)=c(c-1)$.
Exchange the clock names $x,y$ in the word, keeping $R',G$ in their original roles, and prefix
$Y_C$. The sum now starts at $C$, shifting the onset by $C$. Both versions use $O(u)$ locations, so
we may take $u=\Theta(n)$.

\paragraph{Period and location bounds.} In the template of Theorem~\ref{thm:main} put $\xi=B+2$, so
$k=2\xi+a-4$ and $G=2Q-a$. We need $G>k^d$ for every accepting valuation. For each $e\in E$, we
also need an accepting valuation with $G=O(k^p)$ for every sufficiently large $k$, where
$p=\max\{d,d_0\}$ for an absolute constant $d_0$.

Interpolation controls both the size and the spacing of representatives. For a congruence
$Q\equiv f(\xi)\pmod{u\xi+v}$, prescribe $P(-v/u)=f(-v/u)$. If $P,f\in\mathbb Z[Z]$ and
$\gcd(u,v)=1$, Gauss's lemma gives $uZ+v\mid P-f$ in $\mathbb Z[Z]$, so $Q=P(\xi)$ works. Even for
$P$ with rational coefficients, an interpolation identity separates $P(\xi)$ from all other
representatives. It also gives a lower bound on the period without requiring pairwise coprime moduli.

\paragraph{Fields and moduli.} Use the exponential relation of Section~\ref{sec:difference} to set
the scale. Replace $\rho=ez$ by $\rho=ez+i^3$, where a chain of unit reads fixes a new field $i$ to
a positive integer $h$. Write $b=w=2^{ez+h^3}$ and include a field for $b^2$. Use multiplication
gates for the cube and square. For every $z\in\mathcal D$ the exponential relation admits every
nonnegative exponent. Hence the change preserves $E$ and the possibility of zero slack.

A \emph{base witness} satisfies all checks of this system, including $i=h$. Its scale $b$ may vary
with $z$, but $b\ge2^{h^3}$ with equality at zero slack. Let $h_0\ge b^2$ be the largest base
field, excluding derived matrix entries and lengths. Add a field $H\ge h_0$ that does not enter any
multiplication gate. A remainder test enforces $B>bH$ without storing the product. For every
$B>bh_0$, at least one of $H=h_0$ and $H=bh_0$ passes this test.

Let $s$ count the signed indices after expanding the circuit, including both signs of $H$ and of
each of the five fields encoding $X$. This count is independent of $d,M,h$. Put $d_0=s+1$. As in
Section~\ref{sec:reading}, each negative copy immediately precedes its positive copy. The field
factors $m_j(Z)=a_j Z+1$ have roots $\alpha_j=-1/a_j$ in increasing order and prescribed remainders
$f_j(\xi)$ with $f_j(Z)=b_j(Z-2)+\delta_j$ by~\eqref{eq:residues}.

Call the root of a linear factor its \emph{node}. To obtain degree $p$ for the first representative
but $d+1+d_0$ for the period, interpolate at just $p+1$ nodes. Each new test restricts the least
nonnegative remainder of $Q$ modulo its factor evaluated at $\xi$.
\begin{itemize}
  \item The $N_0=p+1-s\ge2$ \textbf{narrow} tests require remainders in $[0,b)$. Their nodes and the field nodes determine $P$. Two narrow factors are $Z+1$ and $Z+d_0+2$; all other narrow nodes lie to the left of both roots.
  \item The $d+d_0-p=\min(d,d_0)$ \textbf{wide} tests require remainders in $[0,B)$. Their factors $2(Z+t)$, $2\le t\le1+\min(d,d_0)$, contribute to the period but not to the interpolation. Their nodes lie strictly between the two specified narrow nodes.
\end{itemize}
This placement ensures that the two signed copies of each field reinforce one another both at $\xi$
and at the wide nodes.

For fixed $e\in E$, the interpolation degree controls the minimum, while all factors contribute to
the period. The lower bound applies to every representative, not just those obtained by interpolation.

\begin{center}
\small\setlength{\tabcolsep}{4pt}\renewcommand{\arraystretch}{1.2}
\begin{tabularx}{\linewidth}{@{}>{\raggedright\arraybackslash}p{.29\linewidth}>{\raggedright\arraybackslash}X>{\raggedright\arraybackslash}p{.29\linewidth}@{}}
\toprule
Quantity & Controlling data & Bound for feasible $k$ \\
\midrule
Every accepting $G$ & $B>bH$ and the signs in $P$ & $G>k^d$ \\
Least accepting $G$ & $p+1$ field and narrow factors & $\Theta_{e,d,M}(k^p)$ \\
Least eventual period & all $d+1+d_0$ factors & $\Theta_{d,M}(k^{d+1+d_0})$ \\
\bottomrule
\end{tabularx}
\end{center}

\paragraph{Choosing the remaining narrow nodes.} Put $K_0=12s!$, $m=\min(M,p)$ and
$U=\lceil\sqrt{p/m}\rceil$. Thus $a_j=K_0(j+1)$ for the field factors. A test for $uZ+v$ costs
$O(u+v/m)$ locations. To keep this cost within $O(U)$, take $u=O(U)$ and $v=O(mU)$. Clearing
denominators will require $\gcd(u,v)=\gcd(u,K_0)=1$. For integers $j,\ell,r$ take
\[
  \begin{gathered}
    u=1+K_0j,\qquad v=\ell u+r,\\
    U\le j<9U,\quad 1\le r\le U,\quad d_0+2\le\ell<d_0+2+m.
  \end{gathered}
\]
Keep only coprime pairs $u,v$. Since $0<r<u$, their reduced fractions $v/u$ are distinct and exceed
$d_0+2$. For fixed $\ell$ a common divisor $q>1$ must divide $r$ and be coprime to $K_0$. Thus
$q\le U$ and $q\mid1+K_0j$ restricts $j$ to one class modulo $q$. At most $(8U/q+1)U/q\le9U^2/q^2$
pairs are lost per $q$. As $\sum_{q\ge2}q^{-2}<3/4$, more than $U^2$ of the $8U^2$ pairs remain for
each $\ell$. This gives at least $mU^2\ge p$ pairs. Choose any $N_0-2$ of them.

\paragraph{The interpolation identity.} Write $m_j(Z)=a_jZ+c_j$ with node $\alpha_j=-c_j/a_j$.
Interpolate over the $p+1$ field and narrow nodes. At narrow nodes take $f_j$ to be the chosen
constant remainder. The interpolant $P(Z)=\sum_j f_j(\alpha_j)L_j(Z)$ uses the Lagrange basis
\[
  L_j(Z)=\gamma_j\prod_{j'\ne j}m_{j'}(Z),\qquad
 \gamma_j=\frac{a_j^p}{\prod_{j'\ne j}(a_jc_{j'}-a_{j'}c_j)}.
\]
Take $D_0$ divisible by $2^{p+1}\prod_{j<j'}|a_jc_{j'}-a_{j'}c_j|$, where the product now includes
the wide factors. The power of two clears the denominators arising from the substitution
$\xi=(k+4-a)/2$. Then $D_0\gamma_j\in2^{p+1}a_j\mathbb Z$ and $D_0P\in2^{p+1}\mathbb Z[Z]$ since
$a_jf_j(\alpha_j)$ is integral. For any solution of the field and narrow congruences write
$Q-f_j(\xi)=n_jm_j(\xi)$ with $n_j\in\mathbb Z$. Using $\sum_j L_j=1$ and
$f_j(\xi)-f_j(\alpha_j)=f'_jm_j(\xi)/a_j$ gives
\[
  \begin{aligned}
    Q-P(\xi)&=\sum_j\big(Q-f_j(\alpha_j)\big)L_j(\xi) \\
      &=\left(\prod_jm_j(\xi)\right)\sum_j\gamma_j\left(n_j+\frac{f'_j}{a_j}\right).
  \end{aligned}
\]
Hence $\prod_jm_j(\xi)$ divides $D_0(Q-P(\xi))$. This also holds for the full list of factors with
zero residues: replace $p$ in $\gamma_j$ by one less than the list size. The same $D_0$ clears all denominators.

\paragraph{Choosing the scale.} Choose the smallest positive integer $D_0$ subject to the
divisibility condition above and the bounds $D_0\ge4^p$ and $8\sum_j|L_j(p+1)|\le D_0$. Here the
$L_j$ use only the field and narrow nodes. Each $L_j$ has coefficients of one sign. Thus
$\sum_j|L_j(\xi)|\le D_0\xi^p$ for $\xi\ge1$ and $\sum_j|L_j(-t)|\le D_0$ at every wide node since
$t\le p+1$. The resulting $D_0$ needs only $O(p^2\log p)$ bits: $mU=O(p)$, so all $a_j,c_j$ are
$O(p)$, there are $O(p^2)$ determinants and $|\gamma_j|\le a_j^p$.

Choose the least positive $h$ with $2^{h^3}>2D_0^2$. Then $h=O(p)$ and $b>2D_0^2$ for every base
witness. To check $i=h$, load $i$, subtract the unit field $h$ times without borrowing, and test
zero. The quotient stays zero. The chain costs $O(h)$ locations and adds no fields. Thus the moduli
used to choose $D_0$ are independent of $h$.

\paragraph{Lower bound for every representative.} Fix a base witness, $H\ge h_0$ and narrow
remainders in $[0,b)$. Assume $B>bH$.

At $\xi\ge1$ the sign of $L_j(\xi)$ is $(-1)^r$ if $r$ interpolation nodes lie to the right of
$\alpha_j$. The field nodes come last, with the negative copy first in each pair. Thus the two
basis polynomials for each field have signs $-,+$. Moving to a wide node $-t$ crosses all $s$ field
nodes and just one narrow node, $-1$. Each field basis polynomial omits its own factor and hence
changes sign $s$ times, an even number. Thus at both evaluation points the contributions of $-u_i$
and $u_i$ add rather than cancel.

Take $(\zeta,\tau)=(\xi,\xi^p)$ or $(-t,1)$. Each factor in $L_j$ satisfies $m_{j'}(\xi)\ge\xi$ and
$|m_{j'}(-t)|\ge1$. Since $D_0\gamma_j$ is a nonzero integer, $|L_j(\zeta)|\ge\tau/D_0$. The two
signed terms for $H$ alone contribute at least $2H\tau/D_0$, while the total contribution of the
signed terms $\delta_j$ is at most $HD_0\tau$. The shifts $b_j(\alpha_j-2)$ have magnitude below
$9<b$, so the shifts and narrow remainders together contribute at most $bD_0\tau$ in absolute
value. Since $H\ge b^2$ and $b>2D_0^2$, we obtain
\[
  \frac{H}{D_0}\tau\le P(\zeta)\le 2D_0H\tau.
\]
For fixed fields and narrow remainders, the bounds at $\xi$ show that $P$ has degree exactly $p$
and positive leading coefficient. Since $H/D_0>4^p$ and $2D_0^2H<bH<B$, we get $0<P(-t)<B$ and $(4B)^p<P(\xi)<\xi^{p+1}/D_0$.

By the interpolation identity, every solution $Q\ne P(\xi)$ differs from $P(\xi)$ by at least
$\prod_jm_j(\xi)/D_0\ge\xi^{p+1}/D_0$. This exceeds $P(\xi)$ itself. Thus a positive representative
either equals $P(\xi)$ or exceeds $\xi^{p+1}/D_0$. In both cases $G=2Q-a>Q>k^d$ since $k=2B+a<4B$
and $p\ge d$.

\paragraph{Attaining the bound.} For these fields, we now choose compatible narrow remainders. It
suffices to find $P\in2\mathbb Z[Z]$ of degree at most $p$ taking the prescribed values
$f_j(\alpha_j)$ at field nodes and integral values in $[0,D_0)\subset[0,b)$ at narrow nodes.
Indeed, the field and narrow factors are primitive, so $Q=P(\xi)$ satisfies their congruences by
Gauss's lemma. Even coefficients give $2(\xi+t)\mid P(\xi)-P(-t)$ for each wide factor, and
$0<P(-t)<B$ by the preceding bounds.

For each field node $j$, let $O_j$ be the product of the other field factors. Start with the polynomial
\[
  -\frac{a_j}{O_j(\alpha_j)}Z O_j(Z)\big(b_j(Z-2)+\delta_j\big).
\]
It takes the prescribed value at $\alpha_j$ and vanishes at every other field node. Its
coefficients are even integers since $O_j(\alpha_j)=(-1)^{s-1-j}j!(s-1-j)!/(j+1)^{s-1}$ and $a_j=12s!(j+1)$.

For each nonintegral narrow node $-v/u$, multiply this term by $1+g m_j(Z)$ with $g\in\mathbb Z$
chosen so that $u+g(u-a_jv)\equiv0\pmod{u^p}$. This is possible because $u$ is coprime to $v$ and
to $K_0$, and every prime dividing $a_j$ divides $K_0$.

Each added factor equals 1 at $\alpha_j$. After all multiplications, the term has degree at most
$s+1+(N_0-2)=p$. At a node $-v/u$, the corresponding factor is an integer multiple of $u^{p-1}$.
The rest of the term has degree at most $p-1$, so its denominator there divides $u^{p-1}$. Hence
the sum of the modified terms takes integral values at every narrow node.

Reduce each narrow value modulo $D_0$ by subtracting an integer multiple of $D_0L_j$. Each
correction belongs to $2\mathbb Z[Z]$ and vanishes at all other interpolation nodes. The resulting
polynomial is the required $P$.

\paragraph{Room in the radix.} Put $Y=B-1$ and $q=\lfloor Y/H\rfloor$. We need $B>bH$, or
equivalently $q\ge b$. Without storing $q$ or $bH$, the clocks test a remainder that rules out
every $q<b$ but may also reject larger quotients. This is why the construction allows $H$ to vary.

After checking the base witness, require the digit $H$ to be at least as large as each base field,
so $h_0\le H<B$. Set $c=1$ if some comparison gives equality ($H=h_0$) and $c=b$ otherwise. Load
$Y$ and subtract $H$ while the result would remain nonnegative. Subtract $Y$ from the remainder
$r=Y-qH$, then add $H+c$ repeatedly until the value is nonnegative. This gives
\[
  (r-Y)\bmod(H+c)=(-qH)\bmod(H+c)=cq\bmod(H+c).
\]
Reject if the result lies in $[1,bc)$ and otherwise clear it. The threshold $bc$ is either $b$ or
$b^2$, both available as fields. Adding or subtracting $Y=B-1$ takes one unit read and a change of
the control quotient (Section~\ref{sec:arithmetic}). The loops are strictly monotone and stay in $[-B,2B]$.

Since $1\le H<B$, we have $q\ge1$. If $q<b$, then $1\le cq<bc\le b^2\le H$, so the test rejects.
Thus passing implies $B>bH$. For $H=h_0$, the converse fails even for arbitrarily large $q$: every
$q\equiv1\pmod{H+1}$ is rejected.

\paragraph{Two choices for $H$.} For a fixed base witness, some $H$ with $h_0\le H<B$ passes this
test if and only if $Y\ge bh_0$. Necessity follows from $B>bH$. For sufficiency take $H=bh_0\le Y$,
so $c=b$. If this choice fails, the remainder
\[
  R=\big(b\lfloor Y/(bh_0)\rfloor\big)\bmod\big(b(h_0+1)\big)
\]
is a multiple of $b$ in $[1,b^2)$, so $b\le R\le b^2-b$. Now take $H=h_0$, so $c=1$. Since
$\lfloor Y/h_0\rfloor=b\lfloor Y/(bh_0)\rfloor+j$ for some $0\le j<b$, the new remainder is
congruent to $R+j$ modulo $h_0+1$. But $b\le R+j<b^2\le h_0$, so $R+j$ is the remainder itself and
this choice passes.

\paragraph{Implementing the new tests.} For each new modulus $m'=u\xi+v>B$, start at digit zero and
use $\mathsf{Read}(m',0)$ with one exit per block. By~\eqref{eq:read} the validated output digit is
$Q-Nm'\in[0,B)$, necessarily $Q\bmod m'$. Conversely, if the remainder is below $B$, then $Q>4B$
makes the quotient positive, so the read realizes this remainder. For a narrow test also check that
the digit is below $b$. Clear the digit after each test.

Within a subtraction block, group consecutive $X_1$ edges into strings of length $m$ and a possibly
shorter final string. Replace each string of length $j$ by $X_j$. Each string starts just after a
reset of $x$, so this preserves elapsed time and strict positivity of delays. Only nonbranching
edges change and $j\le m\le M$. Each block costs $O(u+v/m)=O(U)$ locations, including the wide
tests since $t\le1+d_0$. Outside the chain for $i=h$, each affine update uses a bounded number of
reads independent of $d,M$; in particular $b$ is a field, not a repetition count. Each of the
$O(p+h+1)$ decisions has at most two outgoing chains. As $h=O(p)$ the total cost is $O(pU)=O(d+d^{3/2}/\sqrt M)$.

The tree bound of Lemma~\ref{lem:tree} still applies: the new single-exit reads have $2m'>W$ and
the additional loops terminate. To check a valuation, apply Section~\ref{sec:valuation} to the
augmented circuit, check $i=h$ and $H\ge h_0$, and evaluate the quotient and remainder tests
directly. For fixed $d,M$ this adds a constant number of operations on $O(\ell)$-bit integers,
including divisions with remainder. Both time bounds in Theorem~\ref{thm:main} carry over.

\paragraph{Least eventual period and feasible differences.} For $S_k\ne\varnothing$, each accepting
valuation gives a full residue class of $G$ modulo twice the lcm of all $m_j(\xi)$. Every
nonnegative representative preserves the radix, the fields (including $b$) and the new remainders,
and satisfies $Q>4B$ by~\eqref{eq:residues}. For minimality, consider any infinite arithmetic
progression in $S_k$. For each modulus the remainders of $Q$ lie in a common interval shorter than
half that modulus. For field factors use~\eqref{eq:residues}. For narrow factors use $[0,B/2)$:
even across different witnesses $b<B/2$ since $B>bH$ and $H\ge b^2$. For wide factors use $[0,B)$
since $B<\xi+t$. Thus Section~\ref{sec:synthesis} gives $\pi(k)=2\operatorname{lcm}_j m_j(\xi)$ and $t(k)=0$.

Apply the interpolation identity to all $s+N_0+(d+d_0-p)=d+1+d_0$ factors with $Q$ equal to their
lcm and all prescribed residues zero. Then $P=0$, so the product divides $D_0$ times the lcm. Since
every factor grows linearly in $k$, the least eventual period has order $k^{d+1+d_0}$ on nonempty sections.

If $e\notin E$, all sections are empty. Otherwise fix a base witness, hence also $b,h_0$.
Interpolate separately for $H=h_0$ and $H=bh_0$. For each $B>bh_0$, at least one choice passes the
quotient test and its polynomial realizes all the required remainders. No $B\le bh_0$ works for
this witness. As $B=\lfloor k/2\rfloor-1$, each base witness gives exactly the differences
$k\ge2bh_0+4$. Their union is a final segment.

For fixed $d,M$, zero slack gives $(z,\rho,w)=(0,h^3,2^{h^3})$ independently of $e$. Fix an
auxiliary witness for this triple. As in Section~\ref{sec:difference}, whenever zero slack is
possible we can choose a base witness with $h_0$ polynomially bounded in $e$. Since $b$ is then
fixed, it suffices to enlarge $B_0(e)$ to ensure $B>bh_0$. Positive slack still forces $B>b\ge2^e$.
The same reductions apply with $K(e)=2B_0(e)+2$ and a possibly larger cutoff. For NP membership,
guess a representative below the period and check it as in Section~\ref{sec:difference}.

\paragraph{Period example for Theorem~\ref{thm:periodicity}.} Take $e=1$, replacing $Y_3$ by three
$Y_1$ edges. This input encodes $(0,0,0)$, so $1\in E$ and all sufficiently large differences are
feasible. Since $\Phi(n,M)\le n$ and $\Phi(n,M)^{3/2}\le n\sqrt M$, choosing
$d=\lfloor\epsilon\Phi(n,M)\rfloor$ for a sufficiently small absolute $\epsilon>0$ fits the
location budget for all sufficiently large $n$. The exponent in Theorem~\ref{thm:periodicity} is
then $q=d+1+d_0=\Omega(\Phi(n,M))$.

\section{Minimum Representatives}\label{app:minima}

For Corollary~\ref{cor:minima}, fix $d,M$ and an input $e$ of the template in
Appendix~\ref{app:construction}. Given a positive integer $L$, we seek all $k>0$ for which $S_k$
contains a value at most $Lk^p$, together with $\min S_k$ for each such $k$.

\paragraph{Bounding the fields.} For a feasible $k$, choose an accepting valuation with least $G$,
hence least $Q$. Keep its fields, including $H$, but choose new narrow remainders as in
Appendix~\ref{app:construction} to realize a value of $Q$ below $\xi^{p+1}/D_0$. By minimality the
original $Q$ is also below this bound. The interpolation identity therefore forces $Q=P(\xi)$ for
the \emph{original} narrow remainders.

If the minimum satisfies $G\le Lk^p$, then $H\xi^p/D_0\le Q<G\le Lk^p$ and $k<2\xi$ give
$H\le2^pD_0L$. The two choices of $H$ in Appendix~\ref{app:construction} suffice for existence. To
find the minimum, enumerate every positive $H$ up to this bound and all tuples of base fields
bounded by $H$. Check $i=h$ and all base constraints by evaluating the equations on the proposed
auxiliary values and following each mark to a hit or its first return. Each surviving tuple fixes
$b,c$. Enumerating the narrow remainders in $[0,b)$ now gives a finite list of interpolants $P$.

\paragraph{Residue classes of a candidate.} Require $B>bH$, so all fields fit. The quotient test
depends only on $Y=\xi-3$ modulo $H(H+c)$, since increasing $Y$ by this period increases
$\lfloor Y/H\rfloor$ by $H+c$. For a wide factor $m_j(Z)=2(Z+t)$ put $f_j(Z)=P(-t)$. For each
factor, $P-f_j$ vanishes at its node. Thus $J_j=(P-f_j)/m_j$ satisfies $D_0J_j\in\mathbb Z[Z]$ by
Gauss's lemma. For a wide factor, first divide $D_0(P-f_j)$ and $m_j$ by 2, using the even
coefficients of $D_0P$. It follows that $\xi\bmod D_0$ fixes the fractional parts $\theta_j$ of
$J_j(\xi)$, all multiples of $1/D_0$. The field and narrow congruences hold exactly when
$\theta_j=0$ for each such factor. This also forces $P(\xi)$ to be integral.

For a wide factor the least nonnegative remainder of $P(\xi)$ is $P(-t)+2\theta_j(\xi+t)$. Indeed,
$0<P(-t)\le2D_0H$ and $t\le p+1$, so $P(-t)+t+2<2(\xi+t)/D_0$ by $\xi>B>2D_0^2H$. As
$\theta_j\le1-1/D_0$, the stated remainder is less than $2(\xi+t)$. Since $D_0$ is even,
$\theta_j<1/2$ implies $\theta_j\le1/2-1/D_0$ and the remainder is below $\xi-2=B$. For
$\theta_j\ge1/2$ it exceeds $B$.

Fix $k$ modulo twice the lcm of $D_0$ and the periods $H(H+c)$ in the list. This fixes the phase
$a$ and all required residues of $\xi=(k-a)/2+2$. On this residue class a candidate either never
applies or applies at every $k$ with $B>bH$. In the latter case it realizes $G=F(k)$ with $F(Z)=2P((Z+4-a)/2)-a$.

\paragraph{Ordering the values.} Write $\|F\|_1$ for the sum of the absolute values of the
coefficients of $F$. The factor $2^{p+1}$ in $D_0$ ensures $D_0F\in\mathbb Z[Z]$. Since
$|f_j(\alpha_j)|\le2H$ at all interpolation nodes, $\|(Z+4-a)/2\|_1\le 3/2$ and each $L_j$ has
coefficients of one sign, we get
\[
  \|F\|_1\le 4H\sum_j |L_j(p+1)|+3\le D_0H.
\]
Thus $\|D_0F\|_1\le D_0^2H<B/2$. The scaled difference of two applicable polynomials has integer
coefficients of total absolute value below $B<k$. If the difference is nonzero, its leading term
determines its sign at $k$: the leading coefficient has magnitude at least one, and all lower terms
together have smaller absolute value than the leading term. The argument also applies to
$D_0F-D_0LZ^p$, since only the coefficient of degree $p$ changes. If it cancels, use the highest
remaining nonzero term. Identical polynomials give equality.

Each candidate meeting the budget therefore contributes an infinite arithmetic progression starting
at the first $k$ in its class with $k\ge2bH+4$. Conversely, if the budget is attainable at $k$, the
candidate realizing the minimum contributes a progression containing $k$. At each $k$ in the union
take the lexicographically least coefficient vector in descending powers among the candidates whose
progressions contain $k$. Its polynomial gives $\min S_k$. Beyond the last starting point, the list
of candidates meeting the budget is fixed on each residue class.

\paragraph{Given a feasible difference.} Let $k_*$ be feasible and $B_*=\lfloor k_*/2\rfloor-1$.
Every feasible $k$ admits a witness with $H\le B_*$. For $B\le B_*$ this is automatic. For $B>B_*$,
reuse a base witness from $k_*$. It satisfies $bh_0<B_*$, and at the new radix at least one of
$H=h_0$ and $H=bh_0$ passes. In either case Appendix~\ref{app:construction} realizes
$Q\le2D_0B_*\xi^p$. Since $\xi\le k$, taking $L=4D_0B_*$ covers every feasible $k$. Eventually each
residue class has a fixed minimizing polynomial of degree exactly $p$, since every sufficiently
large $k$ is feasible and every $P$ has degree $p$.

Thus, for every $e\in E$, the ratio $(\min S_k)/k^p$ is bounded on a final segment. Every unbounded
$f:\mathbb N\to\mathbb N$ exceeds that bound somewhere on the segment. Hence imposing
$G\le f(k)k^p$ preserves exactly the inputs in $E$.

\phantomsection\addcontentsline{toc}{section}{Data Availability}
\section*{Data Availability}

All constructions and proofs appear in the paper and its appendices. They require no external data
or software.

\phantomsection\addcontentsline{toc}{section}{Disclosure of AI assistance}
\section*{Disclosure of AI assistance}

Generative AI helped us draft and edit the text, check references, develop the reductions, search
for counterexamples, and check the proofs.

\clearpage
\begingroup
\small
\raggedright
\phantomsection

\endgroup

\addcontentsline{toc}{section}{References}
\begin{thebibliography}{99}
\bibitem{aht}
Agol, I., Hass, J., Thurston, W.: The computational complexity of knot genus and spanning area.
Transactions of the American Mathematical Society 358(9), 3821--3850 (2006).
\href{https://doi.org/10.1090/S0002-9947-05-03919-X}{doi:10.1090/S0002-9947-05-03919-X}.
\href{https://arxiv.org/abs/math/0205057v2}{arXiv:math/0205057v2} (2004).
\href{https://doi.org/10.48550/arXiv.math/0205057}{doi:10.48550/arXiv.math/0205057}

\bibitem{ahv}
Alur, R., Henzinger, T.A., Vardi, M.Y.: Parametric real-time reasoning. In: STOC 1993, pp.
592--601. ACM (1993).
\href{https://doi.org/10.1145/167088.167242}{doi:10.1145/167088.167242}.
\href{https://ecommons.cornell.edu/bitstreams/9677edc3-9ce6-44cd-a86f-c5ad07d22e37/download}{Full report, Cornell TR 93-1345}

\bibitem{alr}
Andr\'{e}, \'{E}., Lime, D., Roux, O.H.: Dense integer-complete synthesis for bounded parametric
timed automata. Logical Methods in Computer Science 22(2), 11:1--11:32 (2026).
\href{https://doi.org/10.46298/lmcs-22(2:11)2026}{doi:10.46298/lmcs-22(2:11)2026}

\bibitem{bbls}
Bene\v{s}, N., Bezd\v{e}k, P., Larsen, K.G., Srba, J.: Language emptiness of continuous-time
parametric timed automata. In: ICALP 2015, Part II. LNCS, vol. 9135, pp. 69--81. Springer, Berlin,
Heidelberg (2015).
\href{https://doi.org/10.1007/978-3-662-47666-6_6}{doi:10.1007/978-3-662-47666-6\_6}.
\href{https://homes.cs.aau.dk/~srba/files/BBLS:ICALP:15.pdf}{Author version cited for theorem numbering}

\bibitem{bo}
Bundala, D., Ouaknine, J.: On parametric timed automata and one-counter machines. Information and
Computation 253, 272--303 (2017).
\href{https://doi.org/10.1016/j.ic.2016.07.011}{doi:10.1016/j.ic.2016.07.011}.
\href{https://people.mpi-sws.org/~joel/publications/advances_parametric-journal16.pdf}{Author version cited for numbering}

\bibitem{godel}
G\"{o}del, K.: \"{U}ber formal unentscheidbare S\"{a}tze der Principia Mathematica und verwandter
Systeme I. Monatshefte f\"{u}r Mathematik und Physik 38(1), 173--198 (1931).
\href{https://doi.org/10.1007/BF01700692}{doi:10.1007/BF01700692}

\bibitem{gh}
G\"{o}ller, S., Hilaire, M.: Reachability in two-parametric timed automata with one parameter is
EXPSPACE-complete. Theory of Computing Systems 68(4), 900--985 (2024).
\href{https://doi.org/10.1007/s00224-023-10121-3}{doi:10.1007/s00224-023-10121-3}

\bibitem{hvh}
Harvey, D., van der Hoeven, J.: Integer multiplication in time $O(n\log n)$. Annals of Mathematics
193(2), 563--617 (2021).
\href{https://doi.org/10.4007/annals.2021.193.2.4}{doi:10.4007/annals.2021.193.2.4}.
\href{https://www.texmacs.org/joris/nlogn/nlogn.pdf}{Author version cited for numbering and pagination}

\bibitem{ma}
Manders, K.L., Adleman, L.: NP-complete decision problems for binary quadratics. Journal of
Computer and System Sciences 16(2), 168--184 (1978).
\href{https://doi.org/10.1016/0022-0000(78)90044-2}{doi:10.1016/0022-0000(78)90044-2}.
\href{https://www2.eecs.berkeley.edu/Pubs/TechRpts/1976/Archive/ERL-m-615.pdf}{Berkeley report ERL-M615} (1976)

\bibitem{matijasevic}
Matijasevi\v{c}, Ju.V.: Diophantine representation of enumerable predicates. Mathematics of the
USSR-Izvestiya 5(1), 1--28 (1971).
\href{https://doi.org/10.1070/IM1971v005n01ABEH001004}{doi:10.1070/IM1971v005n01ABEH001004}

\bibitem{mp}
Mereghetti, C., Pighizzini, G.: Optimal simulations between unary automata. SIAM Journal on
Computing 30(6), 1976--1992 (2001).
\href{https://doi.org/10.1137/S009753979935431X}{doi:10.1137/S009753979935431X}

\bibitem{nogueira}
Nogueira, A.: Almost all interval exchange transformations with flips are nonergodic. Ergodic
Theory and Dynamical Systems 9(3), 515--525 (1989).
\href{https://doi.org/10.1017/S0143385700005150}{doi:10.1017/S0143385700005150}

\bibitem{npt}
Nogueira, A., Pires, B., Troubetzkoy, S.: Orbit structure of interval exchange transformations with
flip. Nonlinearity 26(2), 525--537 (2013).
\href{https://doi.org/10.1088/0951-7715/26/2/525}{doi:10.1088/0951-7715/26/2/525}.
\href{https://arxiv.org/abs/1104.2015v1}{arXiv:1104.2015v1} (2011).
\href{https://doi.org/10.48550/arXiv.1104.2015}{doi:10.48550/arXiv.1104.2015}
\end{thebibliography}
\end{document}